\documentclass[10pt,leqno]{amsart}
\usepackage{graphicx}
\usepackage{subcaption} 
\usepackage{indentfirst,csquotes}

\usepackage{amssymb,amsthm,amsmath}
\usepackage{xcolor,paralist,hyperref,titlesec,fancyhdr,etoolbox}
\usepackage{siunitx}
\usepackage{upgreek}
\usepackage{xtab}
\usepackage{tablefootnote}
\usepackage{color}
\usepackage{textcomp}
\usepackage{soul}
\usepackage{float}

\usepackage{framed} 
\usepackage{multicol} 
\usepackage{tikz}

\usepackage[numbers]{natbib}
\usepackage{enumitem} 

\titleformat{\section}
  {\normalfont\Large\bfseries}
  {\thesection}{1em}{}

\titleformat{\subsection}
  {\normalfont\large\bfseries}
  {\thesubsection}{1em}{}

\titleformat{\subsubsection}
  {\normalfont\large\bfseries}
  {\thesubsubsection}{1em}{}

\hypersetup{
  colorlinks=true,
  linkcolor=blue,   
  citecolor=blue,   
  urlcolor=blue,    
  filecolor=blue
}

\begin{document}
\title[Multitask BO for GTN Model Identification under H-Environment]{A Multitask Bayesian Optimization framework to identify a Gurson-Tvergaard-Needleman constitutive model for an MS1500 steel in hydrogen environment} 
\maketitle

\begin{center}
\normalsize
Tommaso Grossi$^{1,*,\dagger}$, Alessandro Guazzini$^{2,\dagger}$, Lorenzo Romanelli$^{3}$, Carlo Maria Belardini$^{2}$, Bernardo Disma Monelli$^{2}$ 
\\
\vspace{0.2cm}
\end{center}

\vspace{0.2cm}

\begin{center}
\footnotesize
\begin{enumerate}[label=\arabic*., leftmargin=*]
    \item TeCIP Institute,  Scuola Superiore Sant'Anna, Piazza Martiri della Libertà 33  - 56127, Pisa, Italy \\
    \item DICI, Department of Civil and Industrial Engineering, University of Pisa, Largo Lucio Lazzarino 1 - 56122, Pisa, Italy  \\
    \item Department of Industrial Engineering, University of Trento, Via Sommarive 9 - 38123, Trento, Italy \\
\end{enumerate}
    
\end{center}

\let\thefootnote\relax
\footnotetext{$^*$ Corresponding Author: \href{mailto:tommaso.grossi@santannapisa.it}{tommaso.grossi@santannapisa.it}}
\footnotetext{$^\dagger$ These authors equally contributed to this work.} 

\begin{abstract}
In this work, we propose a Multitask Bayesian Optimization framework for identifying constitutive parameters of material models whose calibration typically requires significant computational effort. While the objective function is formally expressed as a residual between experimental and simulated curves of the specimen, we allow a Multitask Gaussian Process to directly learn the entire force–displacement response. This richer representation captures more structural information than the scalar objective alone, improving predictive accuracy and efficiency.  
The surrogate is used iteratively to infer optimal parameter values and to adaptively select new simulation points, balancing exploration of the parameter space with exploitation of current optima. A key advantage of the approach is that the trained surrogate can be reused for new specimens, progressively reducing the number of simulations required for parameter identification.  
The methodology is demonstrated through a case study on the Gurson–Tvergaard–Needleman damage model, applied to MS1500 steel specimens exposed to hydrogen charging at different concentrations. To ensure that the Multitask Gaussian Process effectively represents the simulated curves, the force–displacement data were pre-processed to exclude regions minimally influenced by hydrogen for the concentrations investigated, such as the elastic regime.  The proposed approach demonstrates its effectiveness by allowing the identification of parameter values through a limited number of iterations.  The results are both satisfactory and physically meaningful, confirming the suitability of the GTN model for describing hydrogen embrittlement. The results obtained are very promising, particularly considering that the proposed methodology can be applied not only to different materials but also to other constitutive models whose parameter identification involves computationally demanding procedures.
\end{abstract} 

\bigskip

\section*{Nomenclature}
\begin{tabular}{ll}
AHSSs & Advanced high-strength steels\\
MS--AHSSs & Martensitic steels\\
HE & Hydrogen embrittlement\\
HEI & Hydrogen Embrittlement Index \\
H & Hydrogen\\
HEDE & Hydrogen-enhanced decohesion\\
HELP & Hydrogen-enhanced localized plasticity\\
GTN & Gurson-Tvergaad-Needleman model\\
AIDE & Adsorption-induced dislocation emission\\
FE & Finite element\\
BO & Bayesian Optimization\\
MBO & Multitask Bayesian Optimization\\
GP & Gaussian Process\\
GPR & Gaussian Process Regression\\
RMS & Root Mean Square\\
MAE & Mean Absolute Error\\ 
BFGS & Broyden–Fletcher–Goldfarb–Shanno algorithm\\
$C_\textup{d}$ & Average concentration of hydrogen in ppmw\\
$\sigma_\textup{t}$ & True axial stress\\
$\varepsilon_\textup{t}$ & True axial strain\\
$\varepsilon_\textup{t,pl}$& True plastic strain\\
$F$ & Axial force\\
$u$ & Axial displacement\\
$E$ & Young modulus\\
$A$ & Cross-section area of the prismatic specimen\\
$w$ & Width of the prismatic specimen\\
$t$ & Thickness of the prismatic specimen\\
$L_0$ & Gauge length\\
$l$ & Instant length of the modelled prismatic specimen\\
$\sigma_\textup{eq}$ & Equivalent stress according to Von Mises model\\
$\sigma_\textup{Y}$ & Material hardening rule in the absence of voids\\
$\sigma_\textup{h}$ & Hydrostatic stress\\
$f$ & Voids volume fraction\\
$\dot{f}_\textup{g}$ & Voids growth rate\\
$\dot{f}_\textup{n}$ & Voids nucleation rate\\
$f_0$ & Initial voids volume fraction in the material\\
$\varepsilon_\textup{eq}^{\text{p}}$ & Equivalent plastic strain\\
$\varepsilon_\textup{kk}^{\text{p}}$ & Trace of the plastic strain tensor\\
$q_1,~q_2,~q_3,~S_\textup{N}$ & Known Constants of the Gurson-Tvergaad-Needleman model\\
$f_\textup{N,},~\varepsilon_\textup{N}$ & Constants of the GTN model to be calculated\\
$f_\textup{c},~f_\textup{F}$ & Constants of the GTN model to describe voids coalescence\end{tabular}
\vspace{0.5cm}

\section{Introduction}
The phenomenon of hydrogen embrittlement (HE) in metals is well known and represents a major concern across a wide range of industrial sectors. It affects the automotive industry, oil$\&$gas, aerospace, energy production, nuclear, and marine sectors, where metallic components may operate in harsh environments and are often exposed to hydrogen-containing atmospheres  \cite{Venezuela2020, Valentini2019, Cherubini2018, Chen2021b,Iannuzzi2017, Gangloff2012, Lawal2024,Adukwu2025, Tal-Gutelmacher2005, Young2012, Ma2022}. The degradation mechanisms induced by hydrogen are thus of broad technological relevance, influencing both safety and performance in applications where high reliability is essential.

One example of a category of steels exhibiting HE concerns are Advanced High Strength Steels (AHSSs), which have gained increasing relevance in industrial applications over the past years, particularly within the automotive sector \cite{Kwon2010, Galan2012, Bouaziz2013, Fonstein2015, Tisza2020, Perka2022, Lovicu2012}, but their advantages extend also to other industries seeking improved strength-to-weight ratios. Their combination of high strength, good ductility, and cost-effectiveness allows not only weight reduction and lower greenhouse gas emissions, but also improved energy absorption during impact or crash events \cite{Shaw2001, Gope2005, chao2012development}. These characteristics have made AHSSs a valuable alternative to conventional steels \cite{VanSlycken2006, Baluch2014}.

Within the AHSSs family, Martensitic Advanced High-Strength Steels (MS-AHSSs) have attracted particular attention due to their exceptional strength, good formability, and high impact resistance \cite{Mohrbacher2014, Venezuela2016, Chen2022}. However, their specific microstructural features make them particularly vulnerable to hydrogen embrittlement \cite{Nagao2012, Venezuela2015, Lelliott2025, Shibata2019, Li2010, Eliaz2002, Balytskyi2012}. Hydrogen can be absorbed both during manufacturing processes—such as coating or painting \cite{Lovicu2012, Kim2020}—and during service, when components are exposed to hydrogen-rich or corrosive environments \cite{Venezuela2016, Venezuela2018}.

The presence of hydrogen is known to deteriorate the mechanical performance of steels, leading to reductions in ultimate strength, ductility, and toughness \cite{Liu2013, Campari2023, Li2025}. HE is typically observed in two distinct forms. In the first case, fracture occurs after significant crack growth has developed within the component \cite{Ramamurthy2011, MartinezPaneda2020}. In the second case, fracture takes place without appreciable crack extension, and the material failure is mainly associated with a marked loss of ductility, while the strength remains largely unaffected \cite{Aiello2023}. Several mechanisms have been advanced to explain the underlying processes of HE \cite{Sun2021, Djukic2019, Wasim2021}. Among the most frequently cited are: 
\begin{itemize}
\item the hydrogen-enhanced decohesion (HEDE) model, which postulates that hydrogen weakens atomic bonds along lattice planes or grain boundaries \cite{Sun2019}; 
\item the hydrogen-enhanced localized plasticity (HELP) mechanism, initially proposed by Beachem \cite{Beachem1972}, suggesting that hydrogen lowers the repulsive interactions between dislocations and obstacles, thereby increasing dislocation mobility; 
\end{itemize} 

In \cite{Gobbi2014, Diaz2017}, an initial diffusion model was developed to investigate hydrogen uptake and transport within the material. The outcomes of this model were subsequently used to evaluate the decohesion induced by hydrogen, which was represented in finite element (FE) simulations through cohesive elements combined with a traction–separation law. Later, Huang et al. \cite{Huang2020} applied a phase-field approach to hydrogen embrittlement, attempting to capture simultaneously the contributions of both the HELP and HEDE mechanisms. Within this framework, the HELP effect was introduced by expressing the yield stress as a function of hydrogen concentration, while the HEDE effect was incorporated by reducing the critical energy release rate. 

A promising approach for modelling the influence of HE on the mechanical behaviour of metallic materials lies in the use of continuum damage mechanics formulations, particularly those capable of describing ductile failure in the plastic regime. Among these, the Gurson–Tvergaard–Needleman (GTN) model \cite{Gurson1975, Tvergaard1981, Tvergaard1982, Tvergaard1984} has proven to be highly effective. This model, which can be associated with the HELP mechanism, accounts for damage evolution through the nucleation, growth, and coalescence of microvoids, thus enabling the description of the progressive degradation of the material under hydrogen influence.
Within this framework, hydrogen is considered to promote void growth and accelerate plastic instability, ultimately leading to premature failure \cite{Nagumo2019}. Therefore, GTN-based approaches provide a physically grounded means of reproducing the effects of hydrogen on ductile fracture, allowing for the simulation of both local damage evolution and macroscopic fracture behaviour. In particular, this modelling strategy, coupled with a H-diffusion analysis, may be capable of describing catastrophic failure phenomena such as delayed fracture, where hydrogen-assisted damage accumulation results in a sudden failure after a period of sustained loading \cite{Kim2009, Valentini2019}. 
Several recent studies have successfully applied the GTN framework to the investigation of hydrogen-related damage and fracture behaviour \cite{Yu2019, Depraetere2021, Lin2022, Lin2022a}, demonstrating its potential as a predictive tool for assessing the structural integrity of components operating in hydrogen-rich environments. A deeper understanding of the plastic behaviour of steels affected by HE is not only a step forward towards the safe design of structural components, but also may provide valuable insight into the distribution of hydrogen within the material, which is known to depends on the local stress field, which governs hydrogen trapping and diffusion mechanisms within the microstructure.

The identification of GTN parameters typically demands extensive experimental campaigns to build sufficiently large datasets for parameters estimation. A common strategy is to identify them through experimental testing, formulating an inverse problem in which the parameters are adjusted to minimize the least-squares difference between experimental observations and their corresponding numerical predictions. In some cases, the procedure for estimating the parameters of the GTN model via inverse analysis may result in an ill-posed problem, complicated by the nonlinear interactions among parameters and the sensitivity of the model response to small variations in their values. This process is further complicated by the need for non-standard tests and non-linear elastic-plastic simulations incorporating damage, both of which substantially increase the time and computational effort involved. Traditional strategies in this area often rely on response-surface methodologies \cite{Abbasi2011,Gholipour2019, More2022}, while more recent studies have explored neural network–based approaches \cite{Abbassi2013,Chen2021,Sun2020}.
A method capable of rapidly providing GTN parameters suitable for simulating material behavior under standard operating conditions would therefore constitute a major step forward. 
In these cases, Bayesian Optimization (BO) represents a highly attractive strategy. By employing a Gaussian Process (GP) as a surrogate model for the objective function, BO can efficiently optimize functions that are otherwise computationally expensive to evaluate.

In this work, a methodology is proposed for identifying the parameters of the GTN model through BO, trained on a set of preliminary finite element (FE) simulations. The study focuses on the results of the tensile tests conducted in \cite{Aiello2023} on MS1500 steel under different hydrogen concentrations. In that paper, the GTN model parameters used for the FE simulations were determined through a trial-and-error procedure based on a factorial design, which proved to be very time-consuming and whose results could be improved. In addition, that study did not aim at a fast and systematic estimation of the parameters, as its objectives were different. In the present work, the experimental results obtained from the tensile specimens are employed for parameter identification using the proposed methodology, while the results from the V-notched specimens are used for the implementation of the previously identified parameters on a more complex geometry.

The proposed methodology is general and can be applied to any steel. Moreover, it requires only a limited number of finite element simulations, thus maintaining a low computational cost, and standard tensile tests on smooth specimens.

The paper is structured as follows: Section \ref{Mat_meth} presents the investigated material, the hydrogenation process, the elastic-plastic model and the GTN model. Section \ref{Theory} briefly outlines the theory behind BO and GP, as well as the methodology for parameter identification. Section \ref{R&D} reports the experimental curves and the simulated curves obtained using the GTN model parameters identified through the proposed methodology. In addition, Subsection \ref{Validation} investigates the capability of the GTN parameters identified to reproduce tensile curves of the V-notched specimen. Section \ref{Concl} summarizes the main conclusions of the paper.

\section{Material and methods}
\label{Mat_meth}
\subsection{Material}
A commercial MS-AHSS grade 1500 sheet metal for cold stamping was selected for this study. Its nominal chemical composition, taken from literature \cite{Venezuela2021}, is provided in Table~\ref{tab:chemcomp1500}.
\begin{table}[!ht]
\centering
\caption{Chemical composition (in wt$\%$) of the MS-AHSS 1500 MPa. Values from  \cite{Venezuela2021}.}
\label{tab:chemcomp1500}
\begin{tabular}{cccccccccccccc}
\hline
 C  & Mn  & Si & S & P & Al & Ni & Mo & Cu & Nb & Ti & Cr & B & Fe\\
\hline
 0.20 & 1.61 & 0.36 &  $<$0.01 & 0.01 &  0.033 & 0.02   & 0.02   & 0.01   & 0.01 & 0.02 & 0.03 & 0.0014 & BAL. \\
\hline
\end{tabular}
\end{table}
The alloy was supplied in the form of zinc-coated sheets with dimensions of 610 × 550 × 1.52 \SI{}{\milli\meter}. Metallographic analysis showed that the material has a homogeneous and isotropic martensitic structure. Further details concerning the microstructural characterization are available in \cite{Aiello2023}.

\subsection{Mechanical testing}
\label{mechtest}
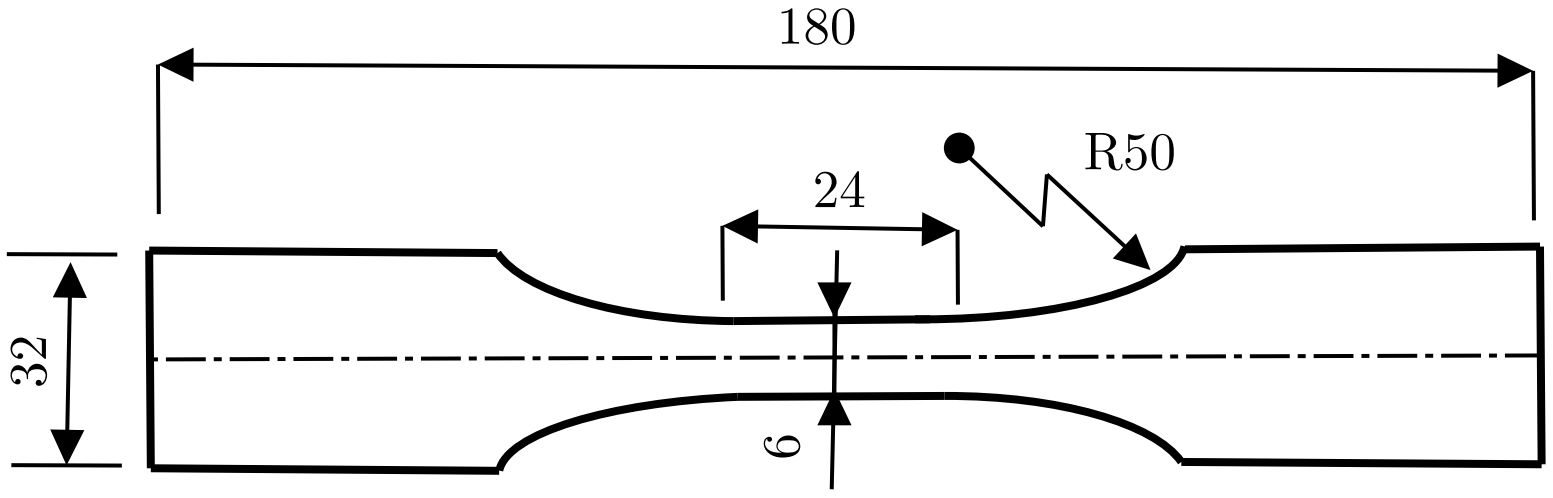
\begin{figure}[!ht]
    \centering

\tikzset{every picture/.style={line width=0.75pt}} 

\begin{tikzpicture}[x=0.75pt,y=0.75pt,yscale=-1,xscale=1]

\draw [color={rgb, 255:red, 0; green, 0; blue, 0 }  ,draw opacity=1 ][line width=1.5]    (308,97) -- (308.41,151.63) ;
\draw [color={rgb, 255:red, 0; green, 0; blue, 0 }  ,draw opacity=1 ][line width=1.5]    (657,96) -- (657.41,150.63) ;
\draw [color={rgb, 255:red, 0; green, 0; blue, 0 }  ,draw opacity=1 ][line width=1.5]    (308,97) -- (395.41,97.63) ;
\draw [color={rgb, 255:red, 0; green, 0; blue, 0 }  ,draw opacity=1 ][line width=1.5]    (308.41,151.63) -- (395.82,152.27) ;
\draw [color={rgb, 255:red, 0; green, 0; blue, 0 }  ,draw opacity=1 ][line width=1.5]    (567.9,96.69) -- (657,96) ;
\draw [color={rgb, 255:red, 0; green, 0; blue, 0 }  ,draw opacity=1 ][line width=1.5]    (567,150.05) -- (657.41,150.63) ;
\draw  [draw opacity=0][line width=1.5]  (454.66,114.7) .. controls (425.97,114.55) and (401.99,107.33) .. (395.41,97.63) -- (455.59,92.25) -- cycle ; \draw  [color={rgb, 255:red, 0; green, 0; blue, 0 }  ,draw opacity=1 ][line width=1.5]  (454.66,114.7) .. controls (425.97,114.55) and (401.99,107.33) .. (395.41,97.63) ;  
\draw  [dash pattern={on 1.5pt off 1.5pt on 7.5pt off 1.5pt}]  (308.2,124.32) -- (368.28,124.14) -- (657.2,123.32) ;
\draw    (313.2,50.33) -- (652.27,51.88) ;
\draw [shift={(655.27,51.9)}, rotate = 180.26] [fill={rgb, 255:red, 0; green, 0; blue, 0 }  ][line width=0.08]  [draw opacity=0] (8.93,-4.29) -- (0,0) -- (8.93,4.29) -- cycle    ;
\draw [shift={(310.2,50.32)}, rotate = 0.26] [fill={rgb, 255:red, 0; green, 0; blue, 0 }  ][line width=0.08]  [draw opacity=0] (8.93,-4.29) -- (0,0) -- (8.93,4.29) -- cycle    ;
\draw    (287.33,147.9) -- (288.21,102.9) ;
\draw [shift={(288.27,99.9)}, rotate = 91.12] [fill={rgb, 255:red, 0; green, 0; blue, 0 }  ][line width=0.08]  [draw opacity=0] (8.93,-4.29) -- (0,0) -- (8.93,4.29) -- cycle    ;
\draw [shift={(287.27,150.9)}, rotate = 271.12] [fill={rgb, 255:red, 0; green, 0; blue, 0 }  ][line width=0.08]  [draw opacity=0] (8.93,-4.29) -- (0,0) -- (8.93,4.29) -- cycle    ;
\draw    (479.95,132.92) -- (479.95,112.92) ;
\draw [shift={(479.95,113.92)}, rotate = 270] [fill={rgb, 255:red, 0; green, 0; blue, 0 }  ][line width=0.08]  [draw opacity=0] (8.93,-4.29) -- (0,0) -- (8.93,4.29) -- cycle    ;
\draw [shift={(479.95,131.92)}, rotate = 90] [fill={rgb, 255:red, 0; green, 0; blue, 0 }  ][line width=0.08]  [draw opacity=0] (8.93,-4.29) -- (0,0) -- (8.93,4.29) -- cycle    ;
\draw    (480.64,96.95) -- (479.27,156.9) ;
\draw    (507.84,91.75) -- (454.84,90.85) ;
\draw [shift={(451.84,90.8)}, rotate = 0.97] [fill={rgb, 255:red, 0; green, 0; blue, 0 }  ][line width=0.08]  [draw opacity=0] (8.93,-4.29) -- (0,0) -- (8.93,4.29) -- cycle    ;
\draw [shift={(510.84,91.8)}, rotate = 180.97] [fill={rgb, 255:red, 0; green, 0; blue, 0 }  ][line width=0.08]  [draw opacity=0] (8.93,-4.29) -- (0,0) -- (8.93,4.29) -- cycle    ;
\draw [line width=1.5]    (454.66,114.7) -- (503.94,114.25) ;
\draw  [draw opacity=0][line width=1.5]  (507.6,133.48) .. controls (536.3,133.39) and (560.33,140.41) .. (567,150.05) -- (506.86,155.94) -- cycle ; \draw  [color={rgb, 255:red, 0; green, 0; blue, 0 }  ,draw opacity=1 ][line width=1.5]  (507.6,133.48) .. controls (536.3,133.39) and (560.33,140.41) .. (567,150.05) ;  
\draw [line width=1.5]    (455.7,133.71) -- (507.6,133.48) ;
\draw  [draw opacity=0][line width=1.5]  (567.78,95.94) .. controls (565.72,106.16) and (537.09,114.26) .. (502.08,114.26) .. controls (501.44,114.26) and (500.8,114.25) .. (500.16,114.25) -- (502.08,94.76) -- cycle ; \draw  [color={rgb, 255:red, 0; green, 0; blue, 0 }  ,draw opacity=1 ][line width=1.5]  (567.78,95.94) .. controls (565.72,106.16) and (537.09,114.26) .. (502.08,114.26) .. controls (501.44,114.26) and (500.8,114.25) .. (500.16,114.25) ;  
\draw  [draw opacity=0][line width=1.5]  (395.84,152.2) .. controls (397.86,142.86) and (423.2,135.14) .. (455.7,133.71) -- (464.99,152.98) -- cycle ; \draw  [color={rgb, 255:red, 0; green, 0; blue, 0 }  ,draw opacity=1 ][line width=1.5]  (395.84,152.2) .. controls (397.86,142.86) and (423.2,135.14) .. (455.7,133.71) ;  
\draw    (272.27,97.9) -- (300,98) ;
\draw    (273.41,150.85) -- (301.14,150.95) ;
\draw    (310.41,87.85) -- (310.2,50.32) ;
\draw    (655.48,89.43) -- (655.27,51.9) ;
\draw    (451.94,109.57) -- (451.84,90.8) ;
\draw    (510.94,110.57) -- (510.84,91.8) ;
\draw    (511.27,71.26) -- (532.27,90.9) ;
\draw    (532.27,90.9) -- (533.27,77.9) ;
\draw    (533.27,77.9) -- (557.07,99.86) ;
\draw [shift={(559.27,101.9)}, rotate = 222.71] [fill={rgb, 255:red, 0; green, 0; blue, 0 }  ][line width=0.08]  [draw opacity=0] (8.93,-4.29) -- (0,0) -- (8.93,4.29) -- cycle    ;
\draw  [fill={rgb, 255:red, 0; green, 0; blue, 0 }  ,fill opacity=1 ] (507.91,71.26) .. controls (507.91,69.4) and (509.42,67.9) .. (511.27,67.9) .. controls (513.13,67.9) and (514.64,69.4) .. (514.64,71.26) .. controls (514.64,73.12) and (513.13,74.63) .. (511.27,74.63) .. controls (509.42,74.63) and (507.91,73.12) .. (507.91,71.26) -- cycle ;

\draw (464,35) node [anchor=north west][inner sep=0.75pt]   [align=left] {180};
\draw (272,133) node [anchor=north west][inner sep=0.75pt]  [rotate=-270] [align=left] {32};
\draw (473,76) node [anchor=north west][inner sep=0.75pt]   [align=left] {24};
\draw (461,151) node [anchor=north west][inner sep=0.75pt]  [rotate=-270] [align=left] {6};
\draw (541,66) node [anchor=north west][inner sep=0.75pt]   [align=left] {R50};

\end{tikzpicture}
    \caption{Un-notched specimen employed for testing (values in  \SI{}{\milli\meter}).}
    \label{fig:specimen}
\end{figure}

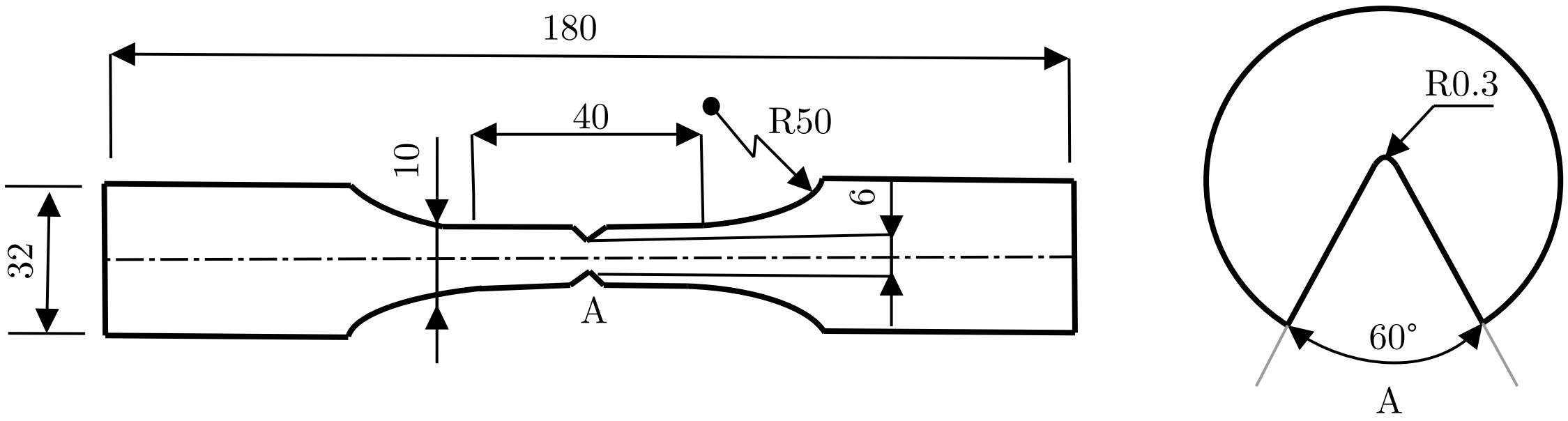
\begin{figure}[!ht]
\centering

\tikzset{every picture/.style={line width=0.75pt}} 

\begin{tikzpicture}[x=0.75pt,y=0.75pt,yscale=-1,xscale=1]

\draw [color={rgb, 255:red, 0; green, 0; blue, 0 }  ,draw opacity=1 ][line width=1.5]    (61,89) -- (61.41,143.63) ;
\draw [color={rgb, 255:red, 0; green, 0; blue, 0 }  ,draw opacity=1 ][line width=1.5]    (410,88) -- (410.41,142.63) ;
\draw [color={rgb, 255:red, 0; green, 0; blue, 0 }  ,draw opacity=1 ][line width=1.5]    (61,89) -- (149.76,89.65) ;
\draw [color={rgb, 255:red, 0; green, 0; blue, 0 }  ,draw opacity=1 ][line width=1.5]    (61.41,143.63) -- (148.82,144.27) ;
\draw [color={rgb, 255:red, 0; green, 0; blue, 0 }  ,draw opacity=1 ][line width=1.5]    (319.43,87.07) -- (410,88) ;
\draw [color={rgb, 255:red, 0; green, 0; blue, 0 }  ,draw opacity=1 ][line width=1.5]    (320,142.05) -- (410.41,142.63) ;
\draw  [draw opacity=0][line width=1.5]  (182.81,104.45) .. controls (167.66,101.22) and (155.82,95.97) .. (149.76,89.65) -- (218.05,79.95) -- cycle ; \draw  [color={rgb, 255:red, 0; green, 0; blue, 0 }  ,draw opacity=1 ][line width=1.5]  (182.81,104.45) .. controls (167.66,101.22) and (155.82,95.97) .. (149.76,89.65) ;  
\draw  [dash pattern={on 1.5pt off 1.5pt on 7.5pt off 1.5pt}]  (61.2,116.32) -- (121.28,116.14) -- (410.2,115.32) ;
\draw    (66.2,42.33) -- (405.27,43.88) ;
\draw [shift={(408.27,43.9)}, rotate = 180.26] [fill={rgb, 255:red, 0; green, 0; blue, 0 }  ][line width=0.08]  [draw opacity=0] (8.93,-4.29) -- (0,0) -- (8.93,4.29) -- cycle    ;
\draw [shift={(63.2,42.32)}, rotate = 0.26] [fill={rgb, 255:red, 0; green, 0; blue, 0 }  ][line width=0.08]  [draw opacity=0] (8.93,-4.29) -- (0,0) -- (8.93,4.29) -- cycle    ;
\draw    (40.33,139.9) -- (41.21,94.9) ;
\draw [shift={(41.27,91.9)}, rotate = 91.12] [fill={rgb, 255:red, 0; green, 0; blue, 0 }  ][line width=0.08]  [draw opacity=0] (8.93,-4.29) -- (0,0) -- (8.93,4.29) -- cycle    ;
\draw [shift={(40.27,142.9)}, rotate = 271.12] [fill={rgb, 255:red, 0; green, 0; blue, 0 }  ][line width=0.08]  [draw opacity=0] (8.93,-4.29) -- (0,0) -- (8.93,4.29) -- cycle    ;
\draw    (180.73,133.53) -- (180.73,102.53) ;
\draw [shift={(180.73,103.53)}, rotate = 270] [fill={rgb, 255:red, 0; green, 0; blue, 0 }  ][line width=0.08]  [draw opacity=0] (8.93,-4.29) -- (0,0) -- (8.93,4.29) -- cycle    ;
\draw [shift={(180.73,132.53)}, rotate = 90] [fill={rgb, 255:red, 0; green, 0; blue, 0 }  ][line width=0.08]  [draw opacity=0] (8.93,-4.29) -- (0,0) -- (8.93,4.29) -- cycle    ;
\draw    (180.84,72.21) -- (180.74,153.65) ;
\draw    (272.84,71.21) -- (196.33,71.21) ;
\draw [shift={(193.33,71.21)}, rotate = 360] [fill={rgb, 255:red, 0; green, 0; blue, 0 }  ][line width=0.08]  [draw opacity=0] (8.93,-4.29) -- (0,0) -- (8.93,4.29) -- cycle    ;
\draw [shift={(275.84,71.21)}, rotate = 180] [fill={rgb, 255:red, 0; green, 0; blue, 0 }  ][line width=0.08]  [draw opacity=0] (8.93,-4.29) -- (0,0) -- (8.93,4.29) -- cycle    ;
\draw [line width=1.5]    (182.81,104.45) -- (229.66,104.6) ;
\draw  [draw opacity=0][line width=1.5]  (270.84,125.86) .. controls (295.14,126.74) and (314.89,133.54) .. (320.34,142.58) -- (264.37,148.06) -- cycle ; \draw  [color={rgb, 255:red, 0; green, 0; blue, 0 }  ,draw opacity=1 ][line width=1.5]  (270.84,125.86) .. controls (295.14,126.74) and (314.89,133.54) .. (320.34,142.58) ;  
\draw [line width=1.5]    (196.13,126.8) -- (228.73,125.53) ;
\draw  [draw opacity=0][line width=1.5]  (319.43,87.07) .. controls (318.4,95.36) and (300.43,102.22) .. (276.54,104.06) -- (263.79,86.32) -- cycle ; \draw  [color={rgb, 255:red, 0; green, 0; blue, 0 }  ,draw opacity=1 ][line width=1.5]  (319.43,87.07) .. controls (318.4,95.36) and (300.43,102.22) .. (276.54,104.06) ;  
\draw  [draw opacity=0][line width=1.5]  (148.87,143.99) .. controls (150.8,136.14) and (170.15,129.43) .. (196.81,126.61) -- (222.9,144.82) -- cycle ; \draw  [color={rgb, 255:red, 0; green, 0; blue, 0 }  ,draw opacity=1 ][line width=1.5]  (148.87,143.99) .. controls (150.8,136.14) and (170.15,129.43) .. (196.81,126.61) ;  
\draw    (25.27,89.9) -- (53,90) ;
\draw    (26.41,142.85) -- (54.14,142.95) ;
\draw    (63.41,79.85) -- (63.2,42.32) ;
\draw    (408.48,81.43) -- (408.27,43.9) ;
\draw    (194,102.15) -- (193.95,92.82) -- (193.33,71.21) ;
\draw    (276.54,104.06) -- (275.84,71.21) ;
\draw    (279.47,61.07) -- (294.8,79.44) ;
\draw    (294.8,79.44) -- (295.54,71.53) ;
\draw    (295.54,71.53) -- (313.88,89.89) ;
\draw [shift={(316,92.01)}, rotate = 225.01] [fill={rgb, 255:red, 0; green, 0; blue, 0 }  ][line width=0.08]  [draw opacity=0] (8.93,-4.29) -- (0,0) -- (8.93,4.29) -- cycle    ;

\draw  [fill={rgb, 255:red, 0; green, 0; blue, 0 }  ,fill opacity=1 ] (276.84,61.07) .. controls (276.84,59.49) and (278.01,58.21) .. (279.47,58.21) .. controls (280.92,58.21) and (282.09,59.49) .. (282.09,61.07) .. controls (282.09,62.65) and (280.92,63.93) .. (279.47,63.93) .. controls (278.01,63.93) and (276.84,62.65) .. (276.84,61.07) -- cycle ;

\draw [line width=1.5]    (241.67,104.58) -- (276.54,104.06) ;
\draw [line width=1.5]    (229.66,104.6) -- (234.73,109.53) ;
\draw [line width=1.5]    (234.73,109.53) -- (241.67,104.58) ;
\draw [line width=1.5]    (240.74,125.51) -- (270.84,125.86) ;
\draw [line width=1.5]    (228.73,125.53) -- (235.67,120.58) ;
\draw [line width=1.5]    (235.67,120.58) -- (240.74,125.51) ;
\draw    (344.33,107.33) -- (234.73,109.53) ;
\draw    (344.33,122.33) -- (238.67,121.58) ;
\draw    (344.33,88.33) -- (344.33,140.33) ;
\draw    (344.33,121.33) -- (344.33,108.33) ;
\draw [shift={(344.33,109.33)}, rotate = 270] [fill={rgb, 255:red, 0; green, 0; blue, 0 }  ][line width=0.08]  [draw opacity=0] (8.93,-4.29) -- (0,0) -- (8.93,4.29) -- cycle    ;
\draw [shift={(344.33,120.33)}, rotate = 90] [fill={rgb, 255:red, 0; green, 0; blue, 0 }  ][line width=0.08]  [draw opacity=0] (8.93,-4.29) -- (0,0) -- (8.93,4.29) -- cycle    ;
\draw [line width=1.5]    (518.41,82.01) -- (486.9,139.99) ;
\draw [line width=1.5]    (526.06,82.48) -- (557.12,139.17) ;
\draw [line width=1.5]    (518.41,82.01) .. controls (520.91,78.97) and (522.82,78.04) .. (526.06,82.48) ;
\draw  [draw opacity=0][line width=1.5]  (486.9,139.99) .. controls (469.29,128.96) and (457.62,109.73) .. (457.62,87.86) .. controls (457.62,53.64) and (486.17,25.9) .. (521.37,25.9) .. controls (556.58,25.9) and (585.13,53.64) .. (585.13,87.86) .. controls (585.13,109.21) and (574.02,128.03) .. (557.12,139.17) -- (521.37,87.86) -- cycle ; \draw  [line width=1.5]  (486.9,139.99) .. controls (469.29,128.96) and (457.62,109.73) .. (457.62,87.86) .. controls (457.62,53.64) and (486.17,25.9) .. (521.37,25.9) .. controls (556.58,25.9) and (585.13,53.64) .. (585.13,87.86) .. controls (585.13,109.21) and (574.02,128.03) .. (557.12,139.17) ;  
\draw    (539.55,60.98) -- (523.79,77.91) ;
\draw [shift={(521.75,80.11)}, rotate = 312.95] [fill={rgb, 255:red, 0; green, 0; blue, 0 }  ][line width=0.08]  [draw opacity=0] (8.93,-4.29) -- (0,0) -- (8.93,4.29) -- cycle    ;
\draw    (489.36,141.85) .. controls (508.9,155.78) and (539.52,159.11) .. (555.44,141.21) ;
\draw [shift={(557.12,139.17)}, rotate = 127.3] [fill={rgb, 255:red, 0; green, 0; blue, 0 }  ][line width=0.08]  [draw opacity=0] (8.93,-4.29) -- (0,0) -- (8.93,4.29) -- cycle    ;
\draw [shift={(486.9,139.99)}, rotate = 38.66] [fill={rgb, 255:red, 0; green, 0; blue, 0 }  ][line width=0.08]  [draw opacity=0] (8.93,-4.29) -- (0,0) -- (8.93,4.29) -- cycle    ;
\draw [color={rgb, 255:red, 155; green, 155; blue, 155 }  ,draw opacity=1 ][line width=0.75]    (475.62,161.9) -- (486.9,139.99) ;
\draw [color={rgb, 255:red, 155; green, 155; blue, 155 }  ,draw opacity=1 ]   (569.62,161.9) -- (557.12,139.17) ;
\draw    (539.55,60.98) -- (561.07,60.98) ;

\draw (217,27) node [anchor=north west][inner sep=0.75pt]   [align=left] {180};
\draw (25,125) node [anchor=north west][inner sep=0.75pt]  [rotate=-270] [align=left] {32};
\draw (228,59) node [anchor=north west][inner sep=0.75pt]   [align=left] {40};
\draw (164,89) node [anchor=north west][inner sep=0.75pt]  [rotate=-270] [align=left] {10};
\draw (328.01,98.67) node [anchor=north west][inner sep=0.75pt]  [rotate=-269.89] [align=left] {6};
\draw (298.39,60.15) node [anchor=north west][inner sep=0.75pt]   [align=left] {R50};
\draw (534.68,46.64) node [anchor=north west][inner sep=0.75pt]   [align=left] {R0.3};
\draw (514.65,137.73) node [anchor=north west][inner sep=0.75pt]   [align=left] {60°};
\draw (230.73,128.53) node [anchor=north west][inner sep=0.75pt]   [align=left] {A};
\draw (517,161) node [anchor=north west][inner sep=0.75pt]   [align=left] {A};

\end{tikzpicture}
\caption{V-notched specimen (values in mm).}
\label{fig_spec_Vnotch}
\end{figure}

Mechanical Slow Strain Rate Tensile Tests (SSRTs) were conducted in accordance with ASTM G129-00 on both as-received and hydrogen pre-charged specimens. Both the un-notched and notched specimens were extracted from the sheet metal by laser cutting, with their axis perpendicular to the rolling direction. Five experimental tests on the un-notched specimens were used to identify the parameters, while three experimental tests were performed to applicate the parameters on the V-notched specimens. The hydrogen concentrations selected for the experimental tests were kept below 1~ppm, as this range is representative of the conditions of practical interest for the intended applications of these materials. For instance, \cite{Aiello2023} reports that at hydrogen concentrations exceeding 1~ppm a Hydrogen Embrittlement index (HEI) greater than 80\% is observed, indicating a severe degradation of the material mechanical properties.
The dimensions of the un-notched specimens and the V-notched specimens are reported in Fig. \ref{fig:specimen} and Fig. \ref{fig_spec_Vnotch}, respectively.

It should be emphasized that the experimental tests conducted on V-notched specimens were not used to identify the parameters of the GTN model; further details on these three experimental tests are provided in Section~\ref{Validation}. 
Tensile SSRTs were carried out using a universal servo-hydraulic testing machine (MTS 100 kN, MTS Systems Corporation, Eden Prairie, MN) under displacement control, with a cross-head speed of $10^{-3}$ mm/s. An MTS 634.31F-25 extensometer, featuring a gauge length of 10 mm, was employed to measure the average strain in the reduced section of the un-notched specimen throughout the test. For the V-notched tests, an MTS 634.12F-24 extensometer with a gauge length of 25 mm was used. Load and elongation were recorded at 25 Hz using the RT3 Data Acquisition System (Trio Sistemi e Misure, Dalmine, Italy). The values of $C_\textup{d}$ measured for the 5 tests with un-notched specimens and the three tests with V-notched specimens are reported in Table \ref{tab:Cdinvestigated}.

\begin{table}[!ht]
\centering
\caption{Values of  $C_\textup{d}$ measured for the 5 tests conducted on the un-notched specimen (A,B,C,D and E) and for the three tests conducted on the V-notched specimen (A1,B1 and C1).}
\label{tab:Cdinvestigated}
\begin{tabular}{ccccccccc}
\hline
ID & A  & B  & C & D & E & A1  & B1  & C1 \\
\hline
 $C_\textup{d}$ &  0.0 & 0.2 & 0.5 & 0.7 & 0.8 &  0.0 & 0.1 & 0.5\\
\hline
\end{tabular}
\end{table}

\subsection{Modelling}
\subsubsection{Elastic-plastic behaviour}
In order to obtain the hardening rule to describe the elastic-plastic behaviour of the material, it was necessary to extract the true stress $\sigma_\textup{t}$ and the true plastic strain $\varepsilon_\textup{t,pl}$ from the experimental data using the following formulas:
\begin{equation}
     \begin{array}{l}
\sigma _{t} \ =\ \dfrac{F}{A_{0}}\left( 1+\dfrac{u}{L_{0}}\right)\\
\\
\varepsilon _\textup{t,pl} =\ln\left( 1+\dfrac{u}{L_{0}}\right) -\dfrac{\sigma _\textup{t}}{E}
\end{array}
\end{equation}
where $F$ is the axial force, $u$ the axial displacement, $A_0$ the initial cross-section, $L_0$ the specimen gauge length and $E$ the Young modulus. The value of the Young modulus $E$ was obtained from the elastic zone of the tensile tests. The true stress and true strain were extracted from the experimental data until the necking, thus to describe the zone over the necking point it is necessary to involve the GTN model, which will be introduced below. A common approach for calculating the true stress-true strain analytical curve is superposing Voce's and Swift's isotropic hardening laws \cite{Aiello2023,Barnwal2019, Yao2022, Zhang2020}.

In this work, the true stress $\sigma_t$ was approximated as a summation of Legendre polynomials of degree ranging from 1 to $n$:
\begin{equation}
\sigma_\textup{t} \approx \sum_{i=1}^{n} a_i P_i(\varepsilon_\textup{t,pl})
\end{equation}
where $a_i$ are the polynomial coefficients and $P_i(\varepsilon_\textup{t,pl})$ are the Legendre polynomials of degree $i$ evaluated at the true plastic strain $\varepsilon_\textup{t,pl}$. The maximum degree $n$ is chosen so that no significant improvement in the representation of the curve is observed with higher orders. This approach has the advantage of providing an accurate and flexible representation of the material response without relying on a specific parametric formulation.

\subsubsection{Gurson-Tvergaard-Needleman's model}
\begin{figure}[!ht]
\centering

\tikzset{every picture/.style={line width=0.75pt}} 

\begin{tikzpicture}[x=0.75pt,y=0.75pt,yscale=-1,xscale=1]

\draw  [line width=1.5]  (118.46,43.24) -- (231.19,62.39) -- (229.55,216.27) -- (116.82,197.12) -- cycle ;
\draw [line width=1.5]    (128.21,28.93) -- (241.38,47.83) ;
\draw [line width=1.5]    (240.33,202.94) -- (241.38,47.83) ;
\draw [line width=1.5]    (118.46,43.24) -- (128.21,28.93) ;
\draw [line width=1.5]    (231.63,62.14) -- (241.38,47.83) ;
\draw [line width=1.5]    (229.55,216.27) -- (240.33,202.94) ;
\draw [line width=1.5]    (44.36,179.2) -- (80.47,186.41) ;
\draw [shift={(84.4,187.2)}, rotate = 191.3] [fill={rgb, 255:red, 0; green, 0; blue, 0 }  ][line width=0.08]  [draw opacity=0] (11.61,-5.58) -- (0,0) -- (11.61,5.58) -- cycle    ;
\draw [line width=1.5]    (44.36,179.2) -- (44.83,148.73) ;
\draw [shift={(44.89,144.73)}, rotate = 90.88] [fill={rgb, 255:red, 0; green, 0; blue, 0 }  ][line width=0.08]  [draw opacity=0] (11.61,-5.58) -- (0,0) -- (11.61,5.58) -- cycle    ;
\draw [line width=1.5]    (44.36,179.2) -- (30.99,194.65) ;
\draw [shift={(28.38,197.67)}, rotate = 310.87] [fill={rgb, 255:red, 0; green, 0; blue, 0 }  ][line width=0.08]  [draw opacity=0] (11.61,-5.58) -- (0,0) -- (11.61,5.58) -- cycle    ;
\draw  [fill={rgb, 255:red, 155; green, 155; blue, 155 }  ,fill opacity=1 ] (134.04,201.15) -- (143.78,216.06) -- (127.58,212.93) -- cycle ;
\draw  [fill={rgb, 255:red, 155; green, 155; blue, 155 }  ,fill opacity=1 ] (117.65,84.8) -- (106.77,91.34) -- (106.43,72.16) -- cycle ;
\draw  [fill={rgb, 255:red, 155; green, 155; blue, 155 }  ,fill opacity=1 ] (155.35,152.67) -- (153.74,165.43) -- (137.78,160.9) -- cycle ;
\draw    (137.4,20.22) -- (244.2,38.35) ;
\draw [shift={(247.16,38.86)}, rotate = 189.64] [fill={rgb, 255:red, 0; green, 0; blue, 0 }  ][line width=0.08]  [draw opacity=0] (8.93,-4.29) -- (0,0) -- (8.93,4.29) -- cycle    ;
\draw [shift={(134.44,19.71)}, rotate = 9.64] [fill={rgb, 255:red, 0; green, 0; blue, 0 }  ][line width=0.08]  [draw opacity=0] (8.93,-4.29) -- (0,0) -- (8.93,4.29) -- cycle    ;
\draw    (253.46,69.49) -- (251.9,217.38) ;
\draw [shift={(251.86,220.38)}, rotate = 270.61] [fill={rgb, 255:red, 0; green, 0; blue, 0 }  ][line width=0.08]  [draw opacity=0] (8.93,-4.29) -- (0,0) -- (8.93,4.29) -- cycle    ;
\draw [shift={(253.5,66.49)}, rotate = 90.61] [fill={rgb, 255:red, 0; green, 0; blue, 0 }  ][line width=0.08]  [draw opacity=0] (8.93,-4.29) -- (0,0) -- (8.93,4.29) -- cycle    ;
\draw    (118.46,43.24) -- (134.44,19.71) ;
\draw    (231.18,62.39) -- (247.16,38.86) ;
\draw    (253.5,66.49) -- (118.46,43.24) ;
\draw    (251.86,220.38) -- (116.83,197.13) ;
\draw    (241.38,47.83) -- (110.47,25.65) ;
\draw    (231.18,62.39) -- (100.73,39.96) ;
\draw    (91.34,55.41) -- (99.17,42.52) ;
\draw [shift={(100.73,39.96)}, rotate = 121.27] [fill={rgb, 255:red, 0; green, 0; blue, 0 }  ][line width=0.08]  [draw opacity=0] (8.93,-4.29) -- (0,0) -- (8.93,4.29) -- cycle    ;
\draw  [fill={rgb, 255:red, 155; green, 155; blue, 155 }  ,fill opacity=1 ] (193.04,212.85) -- (202.78,227.75) -- (186.58,224.62) -- cycle ;
\draw  [fill={rgb, 255:red, 155; green, 155; blue, 155 }  ,fill opacity=1 ] (198.02,162.52) -- (196.41,175.28) -- (180.45,170.75) -- cycle ;
\draw  [fill={rgb, 255:red, 155; green, 155; blue, 155 }  ,fill opacity=1 ] (116.6,166.66) -- (105.72,173.2) -- (105.38,154.02) -- cycle ;
\draw    (120.34,11.41) -- (112.18,23.18) ;
\draw [shift={(110.47,25.65)}, rotate = 304.73] [fill={rgb, 255:red, 0; green, 0; blue, 0 }  ][line width=0.08]  [draw opacity=0] (8.93,-4.29) -- (0,0) -- (8.93,4.29) -- cycle    ;
\draw    (110.47,25.65) -- (100.73,39.96) ;
\draw [line width=1.5]  [dash pattern={on 5.63pt off 4.5pt}]  (240.33,202.94) -- (131.84,184.08) ;
\draw [line width=1.5]  [dash pattern={on 5.63pt off 4.5pt}]  (131.84,184.08) -- (131.29,29.99) ;
\draw [line width=1.5]  [dash pattern={on 5.63pt off 4.5pt}]  (121.06,197.41) -- (131.84,184.08) ;
\draw [line width=1.5]    (429.53,34.25) -- (545.42,52.57) ;
\draw [line width=1.5]    (419.55,48.12) -- (429.53,34.25) ;
\draw [line width=1.5]    (535.44,66.44) -- (545.42,52.57) ;
\draw [line width=1.5]    (343.67,179.88) -- (380.73,186.9) ;
\draw [shift={(384.66,187.64)}, rotate = 190.71] [fill={rgb, 255:red, 0; green, 0; blue, 0 }  ][line width=0.08]  [draw opacity=0] (11.61,-5.58) -- (0,0) -- (11.61,5.58) -- cycle    ;
\draw [line width=1.5]    (343.67,179.88) -- (344.14,150.48) ;
\draw [shift={(344.21,146.48)}, rotate = 90.93] [fill={rgb, 255:red, 0; green, 0; blue, 0 }  ][line width=0.08]  [draw opacity=0] (11.61,-5.58) -- (0,0) -- (11.61,5.58) -- cycle    ;
\draw [line width=1.5]    (343.67,179.88) -- (330,194.84) ;
\draw [shift={(327.3,197.79)}, rotate = 312.43] [fill={rgb, 255:red, 0; green, 0; blue, 0 }  ][line width=0.08]  [draw opacity=0] (11.61,-5.58) -- (0,0) -- (11.61,5.58) -- cycle    ;
\draw  [fill={rgb, 255:red, 155; green, 155; blue, 155 }  ,fill opacity=1 ] (435.5,202.06) -- (445.47,216.5) -- (428.88,213.47) -- cycle ;
\draw  [fill={rgb, 255:red, 155; green, 155; blue, 155 }  ,fill opacity=1 ] (418.72,88.39) -- (407.58,94.73) -- (407.23,76.14) -- cycle ;
\draw  [fill={rgb, 255:red, 155; green, 155; blue, 155 }  ,fill opacity=1 ] (457.32,154.18) -- (455.67,166.55) -- (439.33,162.16) -- cycle ;
\draw    (438.87,25.79) -- (548.37,43.39) ;
\draw [shift={(551.34,43.87)}, rotate = 189.13] [fill={rgb, 255:red, 0; green, 0; blue, 0 }  ][line width=0.08]  [draw opacity=0] (8.93,-4.29) -- (0,0) -- (8.93,4.29) -- cycle    ;
\draw [shift={(435.91,25.32)}, rotate = 9.13] [fill={rgb, 255:red, 0; green, 0; blue, 0 }  ][line width=0.08]  [draw opacity=0] (8.93,-4.29) -- (0,0) -- (8.93,4.29) -- cycle    ;
\draw    (557.79,73.65) -- (556.19,216.79) ;
\draw [shift={(556.15,219.79)}, rotate = 270.64] [fill={rgb, 255:red, 0; green, 0; blue, 0 }  ][line width=0.08]  [draw opacity=0] (8.93,-4.29) -- (0,0) -- (8.93,4.29) -- cycle    ;
\draw [shift={(557.82,70.65)}, rotate = 90.64] [fill={rgb, 255:red, 0; green, 0; blue, 0 }  ][line width=0.08]  [draw opacity=0] (8.93,-4.29) -- (0,0) -- (8.93,4.29) -- cycle    ;
\draw    (419.55,48.12) -- (435.91,25.32) ;
\draw    (534.97,66.67) -- (551.34,43.87) ;
\draw    (557.82,70.65) -- (419.55,48.12) ;
\draw    (556.15,219.79) -- (417.88,197.26) ;
\draw    (545.42,52.57) -- (411.37,31.07) ;
\draw    (534.97,66.67) -- (401.39,44.94) ;
\draw    (391.78,59.91) -- (399.77,47.46) ;
\draw [shift={(401.39,44.94)}, rotate = 122.69] [fill={rgb, 255:red, 0; green, 0; blue, 0 }  ][line width=0.08]  [draw opacity=0] (8.93,-4.29) -- (0,0) -- (8.93,4.29) -- cycle    ;
\draw  [fill={rgb, 255:red, 155; green, 155; blue, 155 }  ,fill opacity=1 ] (475.88,206.74) -- (485.85,221.18) -- (469.27,218.15) -- cycle ;
\draw  [fill={rgb, 255:red, 155; green, 155; blue, 155 }  ,fill opacity=1 ] (501.01,163.72) -- (499.36,176.09) -- (483.02,171.7) -- cycle ;
\draw  [fill={rgb, 255:red, 155; green, 155; blue, 155 }  ,fill opacity=1 ] (417.64,167.73) -- (406.5,174.07) -- (406.15,155.48) -- cycle ;
\draw    (421.47,17.27) -- (413.14,28.65) ;
\draw [shift={(411.37,31.07)}, rotate = 306.22] [fill={rgb, 255:red, 0; green, 0; blue, 0 }  ][line width=0.08]  [draw opacity=0] (8.93,-4.29) -- (0,0) -- (8.93,4.29) -- cycle    ;
\draw    (411.37,31.07) -- (401.39,44.94) ;
\draw [line width=1.5]    (418.47,198.45) -- (419.55,48.12) ;
\draw [line width=1.5]    (533.66,199.02) -- (534.97,66.67) ;
\draw [line width=1.5]    (487.01,208.53) -- (533.66,199.02) ;
\draw [line width=1.5]    (544.1,184.92) -- (545.42,52.57) ;
\draw [line width=1.5]    (418.47,198.45) -- (487.01,208.53) ;
\draw [line width=1.5]    (533.66,199.02) -- (544.1,184.92) ;
\draw [line width=1.5]  [dash pattern={on 5.63pt off 4.5pt}]  (497.46,194.42) -- (544.1,184.92) ;
\draw [line width=1.5]  [dash pattern={on 5.63pt off 4.5pt}]  (487.01,208.53) -- (497.46,194.42) ;
\draw [line width=1.5]  [dash pattern={on 5.63pt off 4.5pt}]  (431.12,184.88) -- (429.53,34.25) ;
\draw [line width=1.5]  [dash pattern={on 5.63pt off 4.5pt}]  (497.46,194.42) -- (431.12,184.88) ;
\draw [line width=1.5]  [dash pattern={on 5.63pt off 4.5pt}]  (420.68,198.99) -- (431.12,184.88) ;

\draw (189.84,12.1) node [anchor=north west][inner sep=0.75pt]    {$w/2$};
\draw (72.24,17.72) node [anchor=north west][inner sep=0.75pt]    {$t/2$};
\draw (256.52,126.7) node [anchor=north west][inner sep=0.75pt]    {$L_{0} /2$};
\draw (155.58,127.78) node [anchor=north west][inner sep=0.75pt]    {$u_{z} =0$};
\draw (136.17,220.92) node [anchor=north west][inner sep=0.75pt]    {$u_{y} =0$};
\draw (58.54,109.23) node [anchor=north west][inner sep=0.75pt]    {$u_{x} =0$};
\draw (59.69,164.21) node [anchor=north west][inner sep=0.75pt]    {$\mathrm{X}$};
\draw (23.76,143) node [anchor=north west][inner sep=0.75pt]    {$\mathrm{Y}$};
\draw (16.85,173.87) node [anchor=north west][inner sep=0.75pt]    {$\mathrm{Z}$};
\draw (485.64,15.7) node [anchor=north west][inner sep=0.75pt]    {$w/2$};
\draw (373.86,24.09) node [anchor=north west][inner sep=0.75pt]    {$t/2$};
\draw (564.17,138.39) node [anchor=north west][inner sep=0.75pt]    {$L_{0} /2$};
\draw (459.09,129.57) node [anchor=north west][inner sep=0.75pt]    {$u_{z} =0$};
\draw (438.26,220.05) node [anchor=north west][inner sep=0.75pt]    {$u_{y} =0$};
\draw (358.77,111.81) node [anchor=north west][inner sep=0.75pt]    {$u_{x} =0$};
\draw (359.52,165.13) node [anchor=north west][inner sep=0.75pt]    {$\mathrm{X}$};
\draw (322.73,144.57) node [anchor=north west][inner sep=0.75pt]    {$\mathrm{Y}$};
\draw (315.65,174.49) node [anchor=north west][inner sep=0.75pt]    {$\mathrm{Z}$};

\end{tikzpicture}
\caption{FE model implemented to simulate the tensile tests on the plain specimens (on the left) and V-notched specimens (on the right) at different concentration of hydrogen.}
\label{FEmodel_ALL} 
\end{figure}
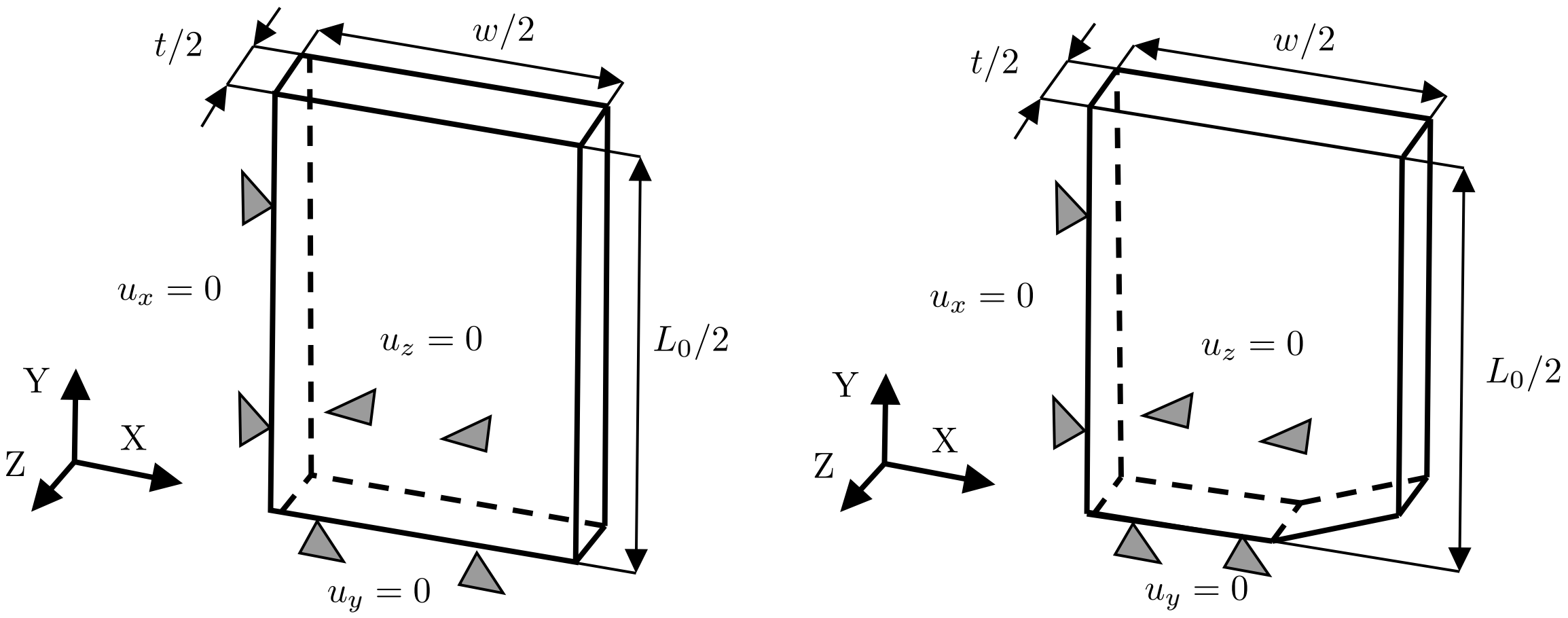

The expression of the yielding surface according to the GTN model is formalised in Eq. \eqref{GTNmain}:
\begin{equation}
\label{GTNmain}
\phi(\sigma_{ij},\sigma_\textup{y},f)=\left(\frac{\sigma_\textup{eq}}{\sigma_\textup{y}}\right)^{2}+2fq_1\text{cosh}\left(\frac{3q_2\sigma_\textup{h}}{2\sigma_\textup{y}}\right)-(1+q_3f^{2})=0.
\end{equation}
In this latter, $\sigma_\textup{eq}$ is the equivalent stress according to the Von Mises model, $\sigma_\textup{y}$ is the material hardening rule in the absence of voids, $\sigma_\textup{h}$ is the hydrostatic stress and $f$ is the void volume fraction. The parameters $q_1$, $q_2$ and $q_3$ are material constants, which, according to the literature as shown in Refs. \cite{Gholipour2019, Aiello2023, Tvergaard1982a, Springmann2005, Kiran2013}, are equal to 1.5, 1 and 2.25, respectively. The term $f$ can be expressed as the sum of three quantities: 
\begin{itemize}
    \item one to account for the nucleation of the voids, $f_\textup{n}$,
    \item one to account for their growth, $f_\textup{g}$,
    \item and one which indicates the initial presence of voids in the material,  $f_0$.
\end{itemize}
The differential equations that govern the temporal evolution of $f_\textup{n}$ and $f_\textup{g}$ are presented in Eqs. \eqref{fgr} and \eqref{fnu}.
\begin{equation}\label{fgr}
   \dot{f_\textup{g}}=(1-f)\varepsilon_\textup{kk}^{\text{p}}
\end{equation}
\begin{equation}
\label{fnu}
\dot{f_\textup{n}}=\frac{f_\textup{N}\dot{\varepsilon}_\textup{eq}^{\text{p}}}{S_\textup{N}\sqrt{2\pi}}\text{exp}\left(-\frac{1}{2}\left(\frac{\varepsilon_\textup{eq}^{\text{p}}-\varepsilon_\textup{N}}{S_\textup{N}}\right)^{2}\right).
 \end{equation}
 The function describing the nucleation of the voids is a Gaussian with mean $\varepsilon_\textup{N}$ and standard deviation $S_\textup{N}$. In Eqs. \eqref{fgr} and \eqref{fnu}, $\varepsilon_\textup{kk}^{\text{p}}$ is the trace of the plastic tensor,   $\varepsilon_\textup{eq}^{\text{p}}$ is the equivalent plastic strain, $S_\textup{N}$ can be taken as 0.05 \cite{Aiello2023, Kiran2013}, while the parameters $f_\textup{N}$ and $\varepsilon_\textup{N}$ are to be evaluated.  In this research, the experimental evidences allowed one to consider a null value of the initial porosity (i.e. $f_0=0$). 
 The void volume fraction $f$ could also be influenced by the coalescence of the voids as shown in Eq. \eqref{fcoal}, 
  \begin{equation}
 \label{fcoal}
f=\begin{cases} f_\textup{n}+f_\textup{g}+f_0~~~\text{if}~~~f<f_\textup{c}\\
\\
f_\textup{c}+\frac{\frac{1}{q_1}-f_\textup{c}}{f_\textup{F}-f_\textup{c}}(f_\textup{n}+f_\textup{g}+f_0-f_\textup{c})~~~\text{if}~~~f>f_\textup{c}
\end{cases}
\end{equation}
 where it is highlighted that below a threshold value, indicated as $f_\textup{c}$,  the void volume fraction can be treated equally to the case without coalescence. In Eq. \eqref{fcoal}, $f_\textup{c}$ and $f_\textup{F}$ are parameters to be numerically evaluated. For this material, as it can be seen from Fig. \ref{Fig:postneck_exp_curves}, the region due to voids-coalescence is negligible. This allowed one to focus only on the void nucleation, neglecting the terms $f_\textup{c}$ and $f_\textup{F}$ from the GTN model.
 In the end, the parameters to be computed were $f_\textup{N}$ and $\varepsilon_\textup{N}$, and they were assumed to vary with the concentration of hydrogen $C_\textup{d}$.  \\
Given the mathematical complexity of the GTN model, it was implemented using the finite element (FE) software \textsc{ANSYS}. The experimental tensile specimen was modeled as a parallelepiped with thickness \( t \), width \( w \), and initial length $L_0$. Owing to the presence of three planes of symmetry, only one-eighth of the specimen was modeled, as shown in Fig.~\ref{FEmodel_ALL} on the left. The corresponding symmetry boundary conditions were imposed as \( u_\textup{x} = 0 \), \( u_\textup{y} = 0 \), and \( u_\textup{z} = 0 \) on the respective symmetry planes.  The actual measured values of \( w \) and \( t \) were used in the FE model instead of the nominal dimensions in order to improve the geometrical accuracy.  The same FE modeling approach was used for the V-notched specimen, as shown in Fig.~\ref{FEmodel_ALL} on the right.

The tensile tests were simulated through a nonlinear analysis by imposing a prescribed displacement \( u \) at the bottom surface of the model. The same modeling strategy was adopted for the V-notched specimens, with the additional refinement of the mesh in the notch region to accurately capture the local stress and strain gradients. 

For FE simulations involving the implementation of the GTN model, it is well known that the results can be sensitive to the mesh size~\cite{LopesPinto2024}. For this reason, the influence of the finite element size on the force–displacement curve obtained from the FE simulations ($f_\textup{N}=0.08 ~~\text{and}~~\varepsilon_\textup{N}=0.005$) was systematically investigated conducting four different simulations. The results of these simulations are reported in Fig. \ref{meshconvergence} (a), while the discretization of the specimen can be found in Appendix \ref{Mesh_model}. It was observed that increasing the number of elements beyond 224 did not change the results. Therefore, the database was constructed using this number of elements, also to reduce computational time.

\begin{figure}[!ht]
\centering
    \begin{minipage}{0.45\textwidth}
        \centering
        \includegraphics[width=\linewidth]{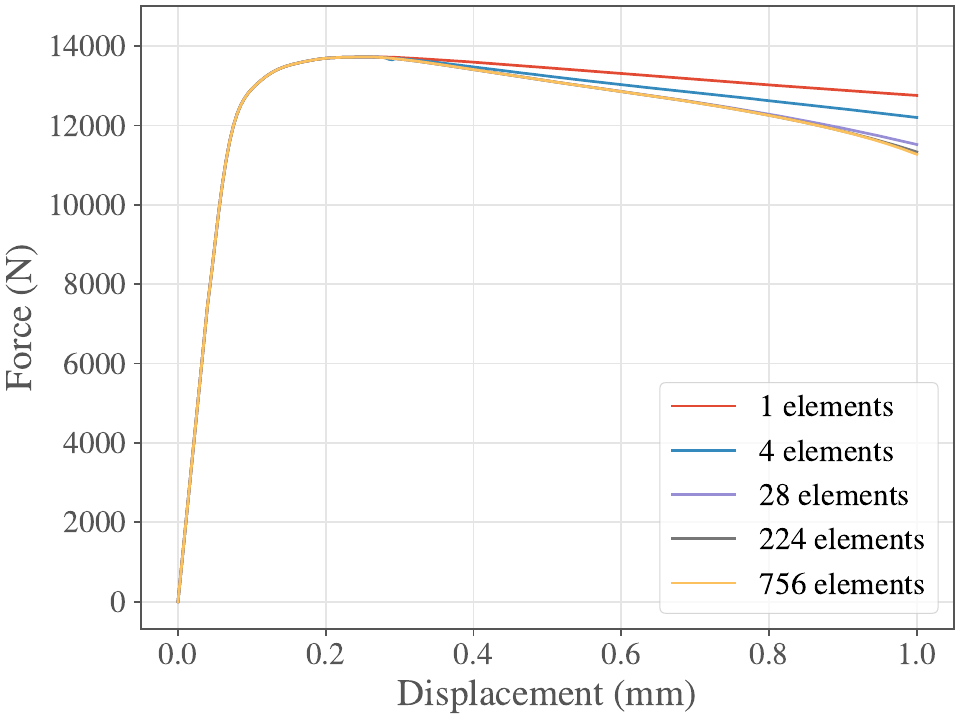}
        \\(a)
    \end{minipage}
    \begin{minipage}{0.45\textwidth}
        \centering
        \includegraphics[width=\linewidth]{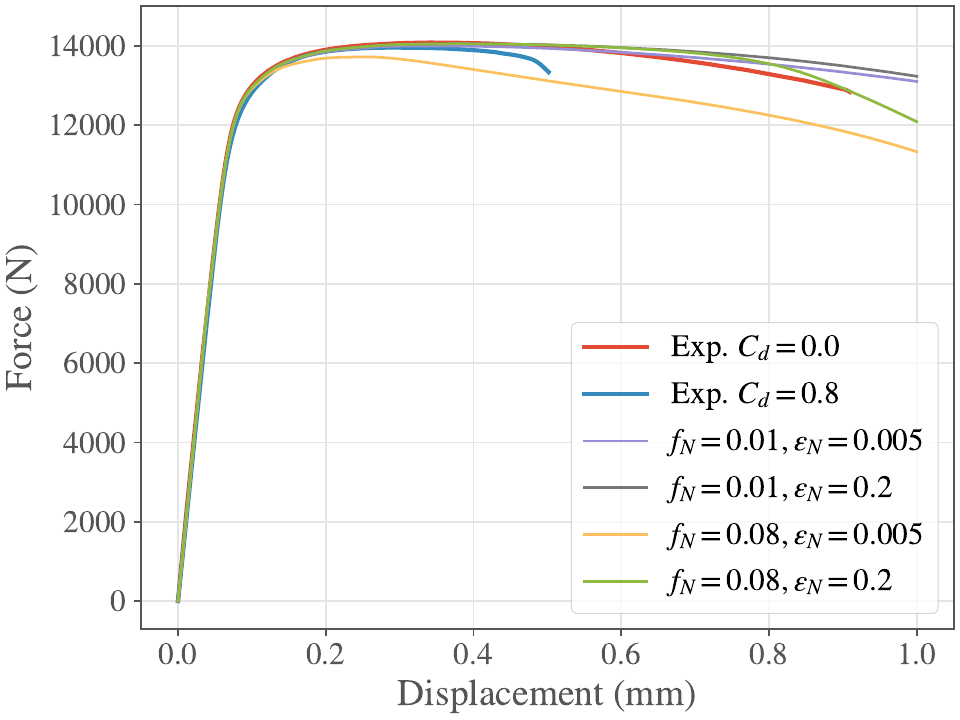}
        \\(b)
    \end{minipage}

    \vspace{0.3cm} 
\caption{(a) Effect of the element size of the mesh on the axial force $F$ and on the axial displacement $u$, (b) definition of the region in which the parameters $f_\textup{N}$ and $\varepsilon_\textup{N}$ should be searched.}
\label{meshconvergence} 
\end{figure}

\begin{figure}
    \centering
    \includegraphics[width=0.6\linewidth]{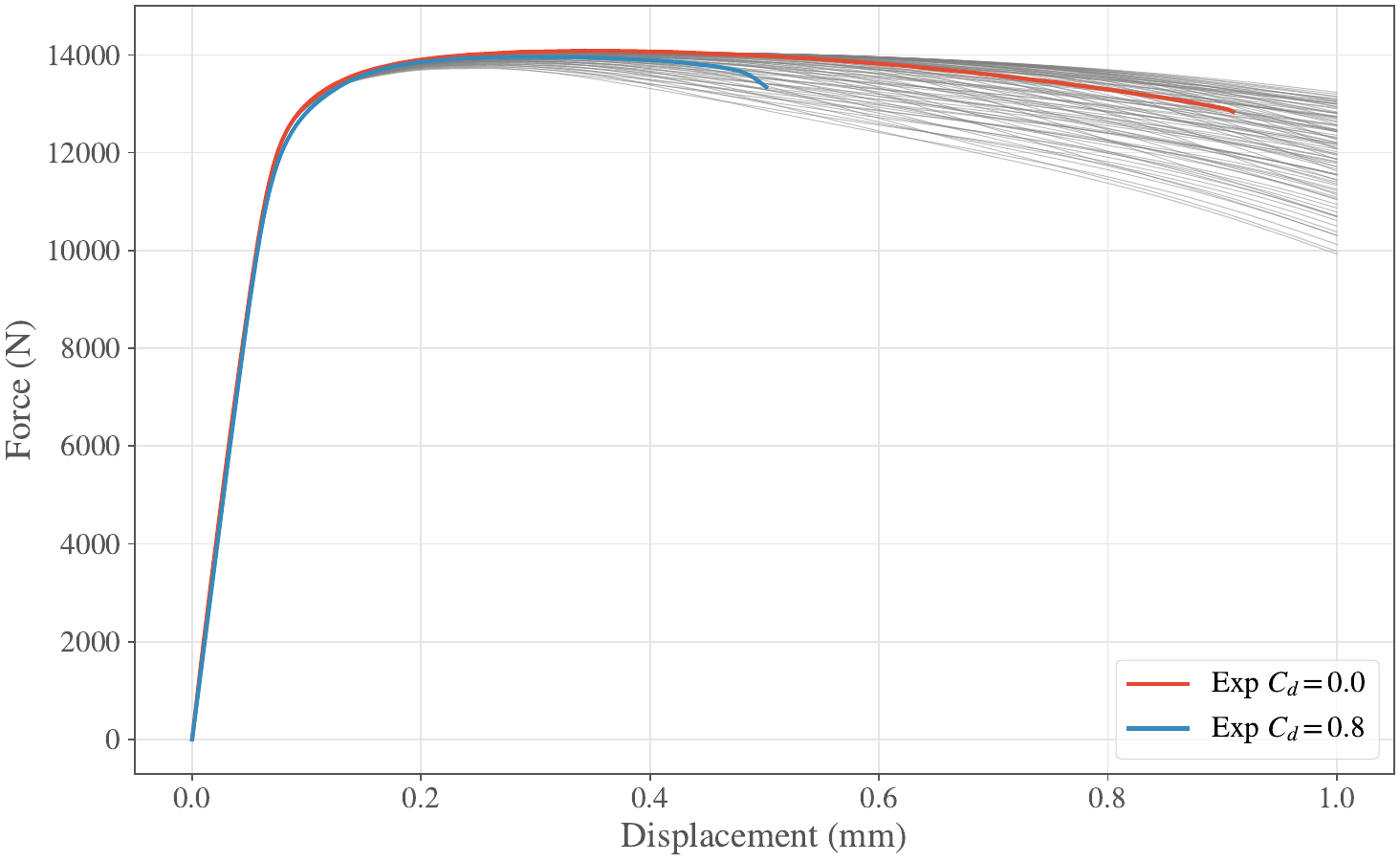}
    \caption{Force-displacement curves (in grey) obtained from the implementation of the 100 parameter pairs in ANSYS.}
    \label{fig:100_simu}
\end{figure}

Given the complexity of the problem, the identification of a range in which the unknown parameters $f_\textup{N}$ and $\varepsilon_\textup{N}$ are located is of fundamental importance in order to safe computational cost and to initialise the parameters in the algorithm. However, according to the authors knowledge, the identification of the GTN parameters to describe the tensile test on hydrogen--embrittled martensitic steel is a novel task, and, except for Ref. \cite{Aiello2023}, other studies were not found. For these latter reasons, the authors took inspiration from the results obtained in other articles regarding the determination of the GTN parameters to describe tensile tests on classical steels \cite{ Aiello2023, Gholipour2019, Springmann2005, Kiran2013, Depraetere2023}. In the end, the authors obtained that the range in which the parameters $f_\textup{N}$ and $\varepsilon_\textup{N}$ are located can be estimated by the two following expressions:
\begin{equation}
\label{range}
\begin{array}{l}
0.010\leq f_\textup{N}\leq 0.080\\
\\
0.005\leq \varepsilon_{\textup{N}}\leq 0.200.
\end{array}
\end{equation}
In Fig. \ref{meshconvergence}(b) the results of the four simulations performed with the extremes of the obtained range
\begin{itemize}
    \item $f_\textup{N}=0.010 ~~\text{and}~~\varepsilon_\textup{N}=0.005$,
    \item  $f_\textup{N}=0.010~~\text{and}~~\varepsilon_\textup{N}=0.200$,
    \item  $f_\textup{N}=0.080~~\text{and}~~\varepsilon_\textup{N}=0.200$,
    \item $ f_\textup{N}=0.080~~\text{and}~~\varepsilon_\textup{N}=0.005$
\end{itemize}
 are reported. It is shown that they enclose the two experimental tensile tests obtained with the lowest ($C_\textup{d}=0.0$) and the highest ($C_\textup{d}=0.8$) concentration of hydrogen. As a consequence, the GTN parameters to represent each of the experimental tensile curves of this research can be found in the ranges described in Eq. \eqref{range}. The two parameter ranges were each divided into 10 sub-intervals, resulting in a grid of 100 possible parameter pairs within which the curve that best reproduces the experimental data was sought.
It is important to highlight that each couple of $f_\textup{N}$ and $\varepsilon_\textup{N}$ corresponds to a precise tensile curve, thus the problem to have multiple solutions to describe the experimental data is avoided. 
Each of the 100 parameter pairs was implemented in an ANSYS simulation, as it can be seen in Fig. \ref{fig:100_simu}, generating the corresponding force–displacement curves and thus creating a comprehensive database. 
With such a large number of simulations, the simplest approach is merely to compute the error for each case. Training a Gaussian Process (GP) on all these simulations would be unnecessary, as the optimal pair can be identified immediately, while the computational effort required for training would outweigh the benefits. The purpose of generating this extensive database is to demonstrate that training the GP on a much smaller subset of randomly selected pairs from the 100 combinations produces equally satisfactory results with low error. It is important to note that Bayesian Optimization is particularly valuable when each simulation is expensive in terms of computational time or resources \cite{agnihotri2020, Snoek2012, Mockus1991, garnett2023}. Performing numerous random simulations would defeat the efficiency that BO is designed to provide. Another thing must be emphasised: the material response up to the onset of necking is nearly identical across all curves, despite variations in the GTN model parameters. The region of the tensile curve where the influence of the GTN model—and, consequently, the effect of hydrogen embrittlement—becomes most evident is the post-necking regime. This is supported by experimental tests, as it could be seen in Section \ref{Tests_exp}.

\section{Theory}
\label{Theory}
\subsection{Multitask Bayesian Optimization}

Let $g : D \subset \mathbb{R}^d \rightarrow \mathbb{R}$ be a black-box real-valued function, and consider the global optimization problem
\begin{equation}
    \max_{x \in D} g(x).
\end{equation}
The term ``black-box'' indicates the absence of any known mathematical structure that would allow one to exploit specialized algorithms---such as convexity or smoothness properties. Moreover, neither gradient nor Hessian information is available for $g(x)$, precluding the use of standard first- or second-order methods. 
A variety of algorithms exist for this class of problems, but all inevitably require repeated evaluations of the objective function. A practically relevant case arises when each evaluation of $g$ is \emph{expensive}, for instance when it requires running a non-linear finite element solver. In such settings, the total optimization time is strongly dominated by the number of evaluations, and thus minimizing them becomes essential. 
Bayesian Optimization (BO) has emerged as an effective framework for this setting. It is a model-based, derivative-free strategy, consisting of two main components:
\begin{enumerate}
    \item  a \textit{surrogate probabilistic model} of the objective function $g$, updated iteratively as new samples are acquired
    \item   an \textit{acquisition function} that guides the choice of the next evaluation point by balancing exploration and exploitation
\end{enumerate}
Gaussian Processes (GPs) are a natural choice for the surrogate model, as they provide not only a predictive mean $\mu(x)$ but also an uncertainty estimate $\sigma(x)$. The GP regression requires the choice of a covariance function represented by the kernel. In this paper the Radial Basis Function (RBF) kernel is employed and it  is defined as
\begin{equation}
    k(x, x') = \aleph_f^2 \exp \left( -\frac{\lVert x - x' \rVert^2}{2\ell^2} \right),
\end{equation}
where $\aleph_f^2$ and $\ell$ are the two hyper-parameters to be tuned. The first is the signal variance, which controls the overall scale of the 
function values, and the second is the length-scale, which determines how 
quickly the correlations decay with the distance between input points $x$ and $x'$. 
Regarding the acquisition function, an important family in BO is based on the notion of \emph{improvement} $I(x)$ over the current best value $g(x^*)$:
\begin{equation}
    I(x) = \max \big(g(x) - g(x^*),\, 0 \big)
\end{equation}
where $g(x^*)$ is the value of the function in the current best solution.
The two most used criterions are the \textit{Probability of Improvement} (PI) and the \textit{Expected Improvement} (EI) \cite{agnihotri2020, Snoek2012, Mockus1991}, which are described in more detail in Appendix \ref{PI_EI_app}.
Among the most widely used acquisition functions in Bayesian Optimization is the Upper Confidence Bound (UCB) criterion. Unlike EI or PI, which are based on improvement statistics, UCB explicitly balances exploration and exploitation by combining the surrogate model’s mean prediction with a multiple of its predictive uncertainty. The UCB at a candidate point $x$ is defined as 
\begin{equation}
    \text{UCB}(x;\,\beta) = \mu(x) + \beta\, \sigma(x),
\end{equation}
where $\mu(x)$ and $\sigma(x)$  denote, respectively, the predictive mean and standard deviation of the Gaussian Process posterior, and $\beta>0$ is a tunable hyper-parameter controlling the exploration–exploitation trade-off. Larger values of $\beta$ encourage exploration of regions with high uncertainty, while smaller values favor exploitation of regions where the surrogate predicts low function values. 
In this paper the UCB criterion will be adopted.

In the multi-task setting, one considers a collection of correlated black-box functions each corresponding to a related task (e.g., different physical conditions). The goal is typically to optimize a target task while leveraging information from auxiliary ones.
Within Multitask BO, the acquisition function is extended to account for uncertainty reduction across tasks, so that sampling an auxiliary task at a lower computational cost can still provide valuable information for the optimization of the target task. 
Some introductory works on GPs, BO, and their extensions to the multi-task case can be found in \cite{Rasmussen2008, garnett2023, gortler2019a, gramacy2020surrogates,agnihotri2020, Mockus1991, Snoek2012}.

\subsection{Identification of GTN parameters}
\label{Ident_mach_learn}
\begin{figure}[!ht]
    \centering

\tikzset{every picture/.style={line width=0.75pt}} 

\begin{tikzpicture}[x=0.75pt,y=0.75pt,yscale=-1,xscale=1]

\draw [color={rgb, 255:red, 245; green, 166; blue, 35 }  ,draw opacity=1 ][line width=2.25]  [dash pattern={on 2.53pt off 3.02pt}]  (149.44,91.89) .. controls (218.75,105.89) and (219.76,105.89) .. (261.95,122.89) .. controls (304.14,139.89) and (374.46,178.76) .. (415.65,240.76) ;
\draw [color={rgb, 255:red, 0; green, 0; blue, 0 }  ,draw opacity=1 ][line width=2.25]    (149.44,91.89) .. controls (242.86,89.71) and (350.35,109.2) .. (416.66,185.2) ;
\draw    (499.33,63.75) -- (385.49,141.39) ;
\draw    (18.84,258.8) -- (19.83,28.29) ;
\draw [shift={(19.84,25.29)}, rotate = 90.25] [fill={rgb, 255:red, 0; green, 0; blue, 0 }  ][line width=0.08]  [draw opacity=0] (8.93,-4.29) -- (0,0) -- (8.93,4.29) -- cycle    ;
\draw    (145.42,259.71) -- (417.66,259.71) (150.42,254.71) -- (150.42,264.71)(155.42,254.71) -- (155.42,264.71)(160.42,254.71) -- (160.42,264.71)(165.42,254.71) -- (165.42,264.71)(170.42,254.71) -- (170.42,264.71)(175.42,254.71) -- (175.42,264.71)(180.42,254.71) -- (180.42,264.71)(185.42,254.71) -- (185.42,264.71)(190.42,254.71) -- (190.42,264.71)(195.42,254.71) -- (195.42,264.71)(200.42,254.71) -- (200.42,264.71)(205.42,254.71) -- (205.42,264.71)(210.42,254.71) -- (210.42,264.71)(215.42,254.71) -- (215.42,264.71)(220.42,254.71) -- (220.42,264.71)(225.42,254.71) -- (225.42,264.71)(230.42,254.71) -- (230.42,264.71)(235.42,254.71) -- (235.42,264.71)(240.42,254.71) -- (240.42,264.71)(245.42,254.71) -- (245.42,264.71)(250.42,254.71) -- (250.42,264.71)(255.42,254.71) -- (255.42,264.71)(260.42,254.71) -- (260.42,264.71)(265.42,254.71) -- (265.42,264.71)(270.42,254.71) -- (270.42,264.71)(275.42,254.71) -- (275.42,264.71)(280.42,254.71) -- (280.42,264.71)(285.42,254.71) -- (285.42,264.71)(290.42,254.71) -- (290.42,264.71)(295.42,254.71) -- (295.42,264.71)(300.42,254.71) -- (300.42,264.71)(305.42,254.71) -- (305.42,264.71)(310.42,254.71) -- (310.42,264.71)(315.42,254.71) -- (315.42,264.71)(320.42,254.71) -- (320.42,264.71)(325.42,254.71) -- (325.42,264.71)(330.42,254.71) -- (330.42,264.71)(335.42,254.71) -- (335.42,264.71)(340.42,254.71) -- (340.42,264.71)(345.42,254.71) -- (345.42,264.71)(350.42,254.71) -- (350.42,264.71)(355.42,254.71) -- (355.42,264.71)(360.42,254.71) -- (360.42,264.71)(365.42,254.71) -- (365.42,264.71)(370.42,254.71) -- (370.42,264.71)(375.42,254.71) -- (375.42,264.71)(380.42,254.71) -- (380.42,264.71)(385.42,254.71) -- (385.42,264.71)(390.42,254.71) -- (390.42,264.71)(395.42,254.71) -- (395.42,264.71)(400.42,254.71) -- (400.42,264.71)(405.42,254.71) -- (405.42,264.71)(410.42,254.71) -- (410.42,264.71)(415.42,254.71) -- (415.42,264.71) ;
\draw   (149.6,294) .. controls (149.57,298.67) and (151.88,301.02) .. (156.55,301.05) -- (273.08,301.88) .. controls (279.75,301.93) and (283.06,304.29) .. (283.03,308.96) .. controls (283.06,304.29) and (286.41,301.98) .. (293.08,302.03)(290.08,302.01) -- (409.61,302.86) .. controls (414.28,302.89) and (416.63,300.58) .. (416.66,295.91) ;
\draw  [fill={rgb, 255:red, 208; green, 2; blue, 27 }  ,fill opacity=1 ] (311.3,148.76) .. controls (311.3,145.51) and (313.94,142.88) .. (317.2,142.88) .. controls (320.46,142.88) and (323.11,145.51) .. (323.11,148.76) .. controls (323.11,152) and (320.46,154.64) .. (317.2,154.64) .. controls (313.94,154.64) and (311.3,152) .. (311.3,148.76) -- cycle ;
\draw  [fill={rgb, 255:red, 208; green, 2; blue, 27 }  ,fill opacity=1 ] (409.75,240.76) .. controls (409.75,237.51) and (412.39,234.88) .. (415.65,234.88) .. controls (418.91,234.88) and (421.56,237.51) .. (421.56,240.76) .. controls (421.56,244) and (418.91,246.64) .. (415.65,246.64) .. controls (412.39,246.64) and (409.75,244) .. (409.75,240.76) -- cycle ;
\draw    (415.71,237.76) -- (416.6,188.2) ;
\draw [shift={(416.66,185.2)}, rotate = 91.04] [fill={rgb, 255:red, 0; green, 0; blue, 0 }  ][line width=0.08]  [draw opacity=0] (8.93,-4.29) -- (0,0) -- (8.93,4.29) -- cycle    ;
\draw [shift={(415.65,240.76)}, rotate = 271.04] [fill={rgb, 255:red, 0; green, 0; blue, 0 }  ][line width=0.08]  [draw opacity=0] (8.93,-4.29) -- (0,0) -- (8.93,4.29) -- cycle    ;
\draw    (317.31,145.76) -- (318.1,123.2) ;
\draw [shift={(318.21,120.2)}, rotate = 92.01] [fill={rgb, 255:red, 0; green, 0; blue, 0 }  ][line width=0.08]  [draw opacity=0] (8.93,-4.29) -- (0,0) -- (8.93,4.29) -- cycle    ;
\draw [shift={(317.2,148.76)}, rotate = 272.01] [fill={rgb, 255:red, 0; green, 0; blue, 0 }  ][line width=0.08]  [draw opacity=0] (8.93,-4.29) -- (0,0) -- (8.93,4.29) -- cycle    ;
\draw    (267.84,201.75) -- (368.44,197.76) ;
\draw  [fill={rgb, 255:red, 208; green, 2; blue, 27 }  ,fill opacity=1 ] (454.89,154.76) -- (497.59,154.76) -- (497.59,149.76) -- (526.06,159.75) -- (497.59,169.75) -- (497.59,164.75) -- (454.89,164.75) -- cycle ;

\draw    (249.9,64.67) -- (310.17,132.76) ;
\draw [line width=2.25]    (18.84,258.8) -- (45.96,162.89) ;
\draw [line width=2.25]    (45.96,162.89) .. controls (59.02,104.89) and (112.27,90.89) .. (149.44,91.89) ;
\draw  [fill={rgb, 255:red, 208; green, 2; blue, 27 }  ,fill opacity=1 ] (143.53,91.89) .. controls (143.53,88.64) and (146.17,86.01) .. (149.44,86.01) .. controls (152.7,86.01) and (155.34,88.64) .. (155.34,91.89) .. controls (155.34,95.14) and (152.7,97.77) .. (149.44,97.77) .. controls (146.17,97.77) and (143.53,95.14) .. (143.53,91.89) -- cycle ;
\draw    (18.84,258.8) -- (145.42,259.71) ;
\draw    (417.66,259.71) -- (440.78,259.71) ;
\draw [shift={(443.78,259.71)}, rotate = 180] [fill={rgb, 255:red, 0; green, 0; blue, 0 }  ][line width=0.08]  [draw opacity=0] (8.93,-4.29) -- (0,0) -- (8.93,4.29) -- cycle    ;

\draw (36.33,29.76) node [anchor=north west][inner sep=0.75pt]  [font=\large]  {$\sigma $};
\draw (452.84,264.67) node [anchor=north west][inner sep=0.75pt]  [font=\large]  {$\varepsilon $};
\draw (141.45,267.69) node [anchor=north west][inner sep=0.75pt]  [font=\large,color={rgb, 255:red, 114; green, 208; blue, 3 }  ,opacity=1 ]  {$\varepsilon _{0}$};
\draw (410.39,17) node [anchor=north west][inner sep=0.75pt]   [align=left] {\begin{minipage}[lt]{132.37pt}\setlength\topsep{0pt}
\begin{center}
"Reference curve" from FEM\\(No GTN)
\end{center}

\end{minipage}};
\draw (255.28,318) node [anchor=north west][inner sep=0.75pt]   [align=left] {100 divisions};
\draw (422.94,204.4) node [anchor=north west][inner sep=0.75pt]    {$\Delta \sigma _{100}$};
\draw (326.47,135.4) node [anchor=north west][inner sep=0.75pt]    {$\Delta \sigma _{i}$};
\draw (146.97,183) node [anchor=north west][inner sep=0.75pt]   [align=left] {\begin{minipage}[lt]{76.41pt}\setlength\topsep{0pt}
\begin{center}
Predicted curve \\from GP output
\end{center}

\end{minipage}};
\draw (395.75,267.05) node [anchor=north west][inner sep=0.75pt]  [font=\large]  {$\varepsilon _{max}$};
\draw (176.02,18) node [anchor=north west][inner sep=0.75pt]   [align=left] {\begin{minipage}[lt]{92.66pt}\setlength\topsep{0pt}
\begin{center}
Values learnt by GP\\during training
\end{center}

\end{minipage}};
\draw (557.49,114.18) node [anchor=north west][inner sep=0.75pt]    {$\begin{pmatrix}
\textcolor[rgb]{0.44,0.8,0.02}{\varepsilon _{0}}\\
\Delta \sigma _{1}\\
\vdots \\
\Delta \sigma _{i}\\
\vdots \\
\Delta \sigma _{100}
\end{pmatrix}$};
\draw (450,125) node [anchor=north west][inner sep=0.75pt]   [align=left] {GP output};

\end{tikzpicture}

    \caption{Determination of GP output vector parameters.}
    \label{fig:GP_discretization}
\end{figure}
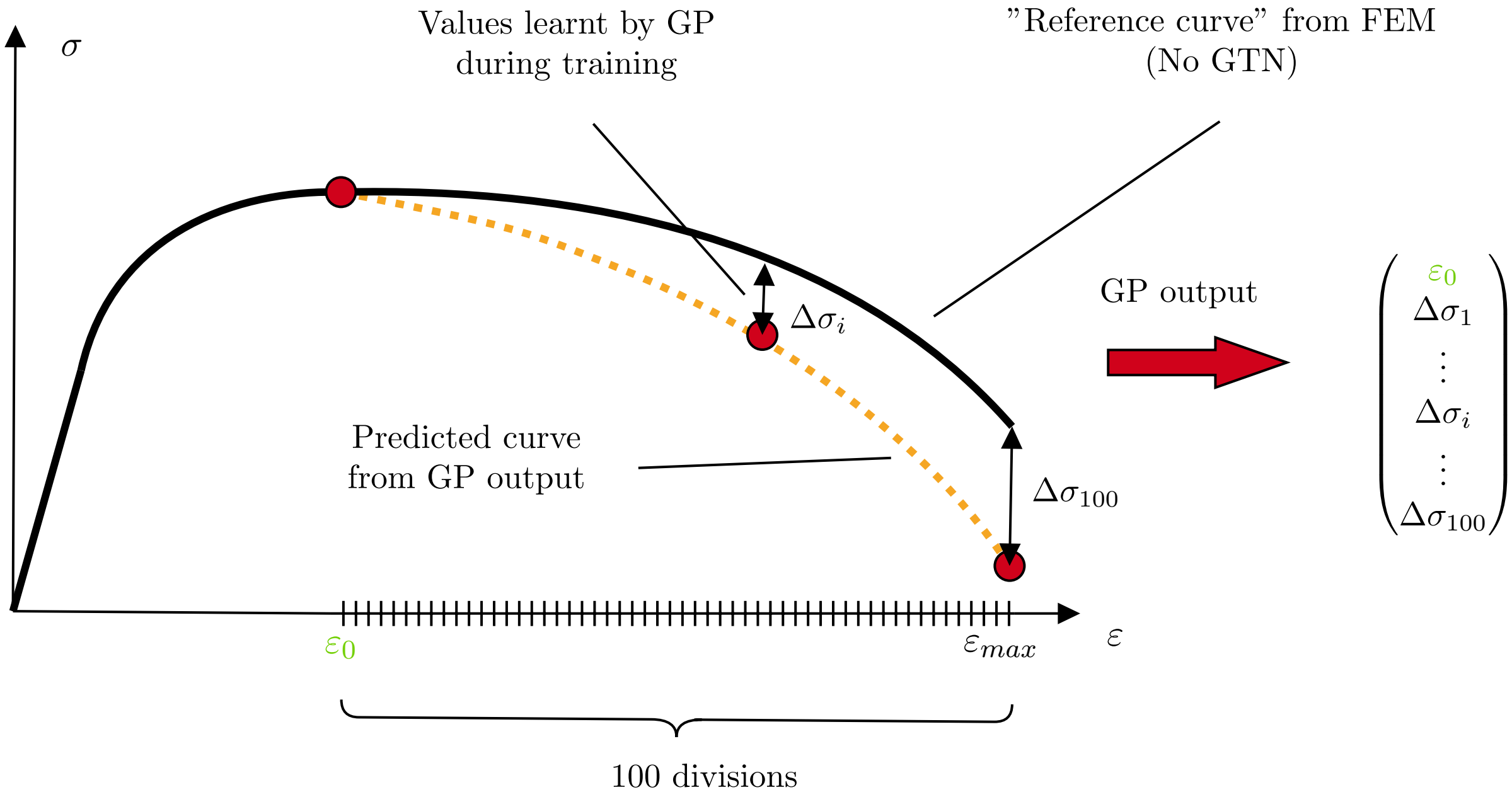

The methodology proposed here has general applicability to all tensile tests conducted at different values of $C _\textup{d}$.
First, a surrogate model of the FE simulations is constructed. In this case, the surrogate is a GP trained on a set of simulations performed for different parameter pairs  ($\varepsilon_\textup{N}$, $f_\textup{N}$)  within the previously defined range (Eq. (\ref{range})). The number of initial simulations must strike a balance: a large number would undermine the computational savings of the proposed method, whereas too few would necessitate an excessive number of Bayesian iterations. In Section \ref{sec_comp_benef} it will be demonstrated that an initial set of 5 simulations at different  ($\varepsilon_\textup{N}$, $f_\textup{N}$) pairs---randomly determined in the database constructed---proved sufficient to ensure a low number of subsequent iterations while still accurately reproducing the experimental curve. In particular, what is reproduced by the GP can be seen in Fig. \ref{fig:GP_discretization}. First, a reference curve is selected, namely the engineering stress–engineering strain curve obtained from the FE analysis at \(C_\textup{d} = 0\) without incorporating the GTN model. 
Compared to the direct reproduction of a finite set of points from the curve at a priori fixed values of $\varepsilon$, this approach offers distinct advantages. Primarily, modeling the differential between the two curves allows for the incorporation of the material’s elastic-plastic curve as a strong inductive bias. This precludes the model from having to learn the curve autonomously—an error-generating process—thereby reducing the requirements for overall expressive power. Furthermore, modeling this discrepancy only in regions where the two curves actually diverge avoids the creation of a database where certain points remain substantially constant across most curve realizations (such as in the elastic regime), only to vary abruptly for extreme values of $C_d$. Such behavior results in a point distribution that deviates significantly from the normality assumption inherent in GP regression. While this notable model mismatch does not hinder the convergence of the Bayesian Optimization per se, it severely limits its rate of convergence \cite{Sollich2001}, as evidenced by our preliminary analyses.  
Once the GP output has been obtained, the simulated curves can be reconstructed.

In this paper the GP regression involves a RBF kernel whose hyper-parameters are initialized at random values and then optimized by maximizing the marginal log-likelihood of the observed data. 
This choice is motivated by the fact that the performance of the GP critically depends on an appropriate choice of the kernel hyper-parameters. Since they are not known a priori, an efficient  approach is required to infer them from the available data and the marginal likelihood plays a central role. In fact, it represents the probability of the observed data under the GP model and by maximizing it with respect to the hyper-parameters, it provides a data-driven criterion for calibrating the GP surrogate without the need of manual tuning. The initial FE simulations are not re-computed for different values of $C_\textup{d}$ but are consistently reused through incorporation in the GP training dataset, since the parameter search intervals remain unchanged.

Once the surrogate model has been trained on preliminary FE simulations, it provides, for each pair of input parameters, the predictive mean and variance of the response.
Then, the next step is to define the loss function, quantifying the discrepancy between the predicted curve for a given parameter pair ($\varepsilon_\textup{N}$, $f_\textup{N}$) and the corresponding experimental curve. In this study, the mean absolute error (MAE) between the stress–strain response predicted by the Gaussian Process (GP) and the corresponding experimental curve 
\begin{equation}
    \text{MAE} = {\frac{1}{n} \sum_{i=1}^{n} \left| y_i - \hat{y}_i \right| }
    \label{MAE}
\end{equation}
is adopted as the loss function, restricted to the portion of the tensile curve approximated by the GP. In Eq. (\ref{MAE}) $y_i$ and $\hat{y}_i$ are components of two vectors with $n$ elements. 
Since Bayesian Optimization requires both the mean and the variance of the loss function, obtained from the GP predicted curves, these quantities must be estimated. At first sight, one might attempt to directly derive them from the GP posterior; however, this approach is not practicable because there is no analytical form for the loss function obtained via MAE. A possible procedure consists in sampling multiple possible curves from the GP posterior for each parameter pair, computing the MAE error for each, and then estimating the mean and variance of the error distribution. A naive Monte Carlo approach to this sampling would yield a highly noisy estimate of the loss function and it would prevent the use of any gradient-based optimization method for the evaluation of the minimum of the acquisition function. To address this issue, we employ quasi-Monte Carlo sampling combined with the reparameterization trick \cite{Wilson2017, Rezende2014, Kingma2022}, which provides smoother and more reliable estimates of the loss function while keeping the computational cost under control. This sampling strategy constructs the stochastic component only once by generating a certain number of base samples from a standard normal distribution $\mathcal{N}(0,1)$. In practice, the stress--strain curves drawn from the GP at a given parameter pair are produced by adjusting the original $\mathcal{N}(0,1)$ samples according to the local predicted mean and variance. 
The key advantage of the reparameterization trick is that it separates the stochastic component from the parametric dependence in the sampling process. For example, instead of sampling directly from a normal distribution $ X \sim \mathcal{N}(\mu, \sigma^2)$, the variable can be equivalently expressed as
\begin{equation}
    X = \mu + \sigma \, \epsilon, \qquad \epsilon \sim \mathcal{N}(0,1).
\end{equation}
The same set of random values \(\epsilon\)---called ``base sample''---can be reused across different iterations, reducing variability.  This approach ensures that the acquisition function is smooth across neighboring points in the parameter space, since the same base randomness is reused and does not introduce spurious statistical variability. Consequently, the mean and variance values obtained are, by definition, sample estimates. While this introduces a shared bias across points, the bias is consistent and enables the exploitation of efficient gradient-based optimization algorithms. Overall, the reparameterization trick improves both the efficiency and reliability of sampling-based optimization procedures. It is important to emphasize that the quasi–Monte Carlo method with reparameterization is specifically implemented to enable the minimization of the acquisition function---rather than the loss---using gradient-based methods. In Bayesian Optimization theory, the selection of the new point to evaluate is in fact the result of optimizing the acquisition function.

\begin{figure}[!ht]
    \centering

\tikzset{every picture/.style={line width=0.75pt}} 

\begin{tikzpicture}[x=0.75pt,y=0.75pt,yscale=-1,xscale=1]

\draw   (91.48,223.57) .. controls (91.48,216.86) and (96.92,211.42) .. (103.63,211.42) -- (189.4,211.42) .. controls (196.12,211.42) and (201.56,216.86) .. (201.56,223.57) -- (201.56,260.04) .. controls (201.56,266.76) and (196.12,272.2) .. (189.4,272.2) -- (103.63,272.2) .. controls (96.92,272.2) and (91.48,266.76) .. (91.48,260.04) -- cycle ;
\draw   (200.05,54.01) .. controls (200.05,47.85) and (205.05,42.86) .. (211.21,42.86) -- (347.68,42.86) .. controls (353.84,42.86) and (358.84,47.85) .. (358.84,54.01) -- (358.84,87.49) .. controls (358.84,93.65) and (353.84,98.65) .. (347.68,98.65) -- (211.21,98.65) .. controls (205.05,98.65) and (200.05,93.65) .. (200.05,87.49) -- cycle ;
\draw   (422.32,206.92) .. controls (422.32,195.55) and (431.54,186.32) .. (442.92,186.32) -- (523.24,186.32) .. controls (534.62,186.32) and (543.84,195.55) .. (543.84,206.92) -- (543.84,268.72) .. controls (543.84,280.1) and (534.62,289.32) .. (523.24,289.32) -- (442.92,289.32) .. controls (431.54,289.32) and (422.32,280.1) .. (422.32,268.72) -- cycle ;
\draw [line width=1.5]    (181.71,160.21) -- (181.71,207.42) ;
\draw [shift={(181.71,211.42)}, rotate = 270] [fill={rgb, 255:red, 0; green, 0; blue, 0 }  ][line width=0.08]  [draw opacity=0] (11.61,-5.58) -- (0,0) -- (11.61,5.58) -- cycle    ;
\draw [line width=1.5]    (200.94,242.28) -- (234.06,242.28) ;
\draw [shift={(238.06,242.28)}, rotate = 180] [fill={rgb, 255:red, 0; green, 0; blue, 0 }  ][line width=0.08]  [draw opacity=0] (11.61,-5.58) -- (0,0) -- (11.61,5.58) -- cycle    ;
\draw  (244.84,271.69) -- (359.26,271.69)(256.28,197.32) -- (256.28,279.96) (352.26,266.69) -- (359.26,271.69) -- (352.26,276.69) (251.28,204.32) -- (256.28,197.32) -- (261.28,204.32)  ;
\draw [line width=1.5]    (371.85,242.01) -- (416.96,241.95) ;
\draw [shift={(420.96,241.95)}, rotate = 179.93] [fill={rgb, 255:red, 0; green, 0; blue, 0 }  ][line width=0.08]  [draw opacity=0] (11.61,-5.58) -- (0,0) -- (11.61,5.58) -- cycle    ;
\draw [line width=1.5]    (478.65,132.46) -- (478.82,181.42) ;
\draw [shift={(478.84,185.42)}, rotate = 269.79] [fill={rgb, 255:red, 0; green, 0; blue, 0 }  ][line width=0.08]  [draw opacity=0] (11.61,-5.58) -- (0,0) -- (11.61,5.58) -- cycle    ;
\draw  (418.54,116.17) -- (532.96,116.17)(429.98,41.8) -- (429.98,124.43) (525.96,111.17) -- (532.96,116.17) -- (525.96,121.17) (424.98,48.8) -- (429.98,41.8) -- (434.98,48.8)  ;
\draw [color={rgb, 255:red, 25; green, 38; blue, 228 }  ,draw opacity=1 ][line width=2.25]    (429.98,116.17) -- (436.06,63.48) ;
\draw [color={rgb, 255:red, 25; green, 38; blue, 228 }  ,draw opacity=1 ][line width=2.25]    (436.06,63.48) .. controls (438.52,43.87) and (460.98,42.21) .. (483.15,42.33) ;
\draw   (412.59,48.89) .. controls (412.59,37.36) and (421.93,28.02) .. (433.45,28.02) -- (524.2,28.02) .. controls (535.72,28.02) and (545.06,37.36) .. (545.06,48.89) -- (545.06,111.49) .. controls (545.06,123.02) and (535.72,132.36) .. (524.2,132.36) -- (433.45,132.36) .. controls (421.93,132.36) and (412.59,123.02) .. (412.59,111.49) -- cycle ;
\draw [color={rgb, 255:red, 25; green, 38; blue, 228 }  ,draw opacity=1 ][line width=2.25]    (482.5,42.33) .. controls (494.7,42.21) and (527.96,42.33) .. (528.23,69.7) ;
\draw   (238.88,208.93) .. controls (238.88,197.4) and (248.23,188.06) .. (259.75,188.06) -- (350.49,188.06) .. controls (362.02,188.06) and (371.36,197.4) .. (371.36,208.93) -- (371.36,271.54) .. controls (371.36,283.06) and (362.02,292.41) .. (350.49,292.41) -- (259.75,292.41) .. controls (248.23,292.41) and (238.88,283.06) .. (238.88,271.54) -- cycle ;
\draw [line width=1.5]    (544.84,242.42) -- (592.51,242.04) ;
\draw [shift={(596.51,242.01)}, rotate = 179.55] [fill={rgb, 255:red, 0; green, 0; blue, 0 }  ][line width=0.08]  [draw opacity=0] (11.61,-5.58) -- (0,0) -- (11.61,5.58) -- cycle    ;
\draw [line width=1.5]    (485.95,290.06) -- (485.34,346.72) ;
\draw [line width=1.5]    (485.34,346.72) -- (43.01,344.99) ;
\draw [line width=1.5]    (44.31,70.38) -- (43.01,344.99) ;
\draw [line width=1.5]    (44.31,70.38) -- (88.84,70.41) ;
\draw [shift={(92.84,70.42)}, rotate = 180.05] [fill={rgb, 255:red, 0; green, 0; blue, 0 }  ][line width=0.08]  [draw opacity=0] (11.61,-5.58) -- (0,0) -- (11.61,5.58) -- cycle    ;
\draw  [line width=0.75]  (596.51,242.08) .. controls (596.51,230.67) and (605.98,221.42) .. (617.67,221.42) .. controls (629.36,221.42) and (638.83,230.67) .. (638.83,242.08) .. controls (638.83,253.5) and (629.36,262.75) .. (617.67,262.75) .. controls (605.98,262.75) and (596.51,253.5) .. (596.51,242.08) -- cycle ;
\draw [line width=1.5]    (163.84,70.42) -- (195.29,70.38) ;
\draw [shift={(199.29,70.38)}, rotate = 179.94] [fill={rgb, 255:red, 0; green, 0; blue, 0 }  ][line width=0.08]  [draw opacity=0] (11.61,-5.58) -- (0,0) -- (11.61,5.58) -- cycle    ;
\draw [line width=1.5]    (254.64,160.94) -- (181.71,160.21) ;
\draw [line width=1.5]    (254.64,98.86) -- (254.64,160.94) ;
\draw [color={rgb, 255:red, 0; green, 0; blue, 0 }  ,draw opacity=1 ][line width=1.5]  [dash pattern={on 5.63pt off 4.5pt}]  (134.83,139.76) -- (133.45,207.03) ;
\draw [shift={(133.37,211.03)}, rotate = 271.17] [fill={rgb, 255:red, 0; green, 0; blue, 0 }  ,fill opacity=1 ][line width=0.08]  [draw opacity=0] (11.61,-5.58) -- (0,0) -- (11.61,5.58) -- cycle    ;
\draw [color={rgb, 255:red, 0; green, 0; blue, 0 }  ,draw opacity=1 ][line width=1.5]  [dash pattern={on 5.63pt off 4.5pt}]  (233.18,139.76) -- (134.83,139.76) ;
\draw [color={rgb, 255:red, 0; green, 0; blue, 0 }  ,draw opacity=1 ][line width=1.5]  [dash pattern={on 5.63pt off 4.5pt}]  (233.18,99.59) -- (233.18,139.76) ;
\draw  [color={rgb, 255:red, 208; green, 2; blue, 27 }  ,draw opacity=1 ][dash pattern={on 5.63pt off 4.5pt}][line width=1.5]  (79.59,201.59) .. controls (79.59,186.03) and (92.2,173.42) .. (107.76,173.42) -- (552.7,173.42) .. controls (568.26,173.42) and (580.88,186.03) .. (580.88,201.59) -- (580.88,286.13) .. controls (580.88,301.69) and (568.26,314.3) .. (552.7,314.3) -- (107.76,314.3) .. controls (92.2,314.3) and (79.59,301.69) .. (79.59,286.13) -- cycle ;
\draw  [draw opacity=0][fill={rgb, 255:red, 9; green, 236; blue, 215 }  ,fill opacity=0.71 ][line width=1.5]  (281.88,60.33) -- (281.86,86.09) -- (230.33,86.03) -- (230.35,60.26) -- cycle ; \draw  [line width=1.5]  (281.87,68.92) -- (230.34,68.85)(281.87,77.5) -- (230.34,77.44) ; \draw  [line width=1.5]  (273.29,60.32) -- (273.27,86.08)(264.7,60.31) -- (264.69,86.07)(256.11,60.3) -- (256.1,86.06)(247.53,60.28) -- (247.51,86.05)(238.94,60.27) -- (238.92,86.04) ; \draw  [line width=1.5]  (281.88,60.33) -- (281.86,86.09) -- (230.33,86.03) -- (230.35,60.26) -- cycle ;
\draw   (228.72,86.03) -- (220.84,93.65) -- (220.85,79.09) -- cycle ;
\draw   (228.73,60.26) -- (220.86,67.89) -- (220.87,53.32) -- cycle ;
\draw    (282.03,73.93) -- (303.33,74.31) ;
\draw [shift={(306.33,74.37)}, rotate = 181.04] [fill={rgb, 255:red, 0; green, 0; blue, 0 }  ][line width=0.08]  [draw opacity=0] (8.93,-4.29) -- (0,0) -- (8.93,4.29) -- cycle    ;
\draw   (451,235) .. controls (474.33,288.33) and (497.67,288.33) .. (521,235) ;
\draw  [fill={rgb, 255:red, 208; green, 2; blue, 27 }  ,fill opacity=1 ] (480.12,275) .. controls (480.12,271.75) and (482.75,269.12) .. (486,269.12) .. controls (489.25,269.12) and (491.88,271.75) .. (491.88,275) .. controls (491.88,278.25) and (489.25,280.88) .. (486,280.88) .. controls (482.75,280.88) and (480.12,278.25) .. (480.12,275) -- cycle ;
\draw [color={rgb, 255:red, 245; green, 166; blue, 35 }  ,draw opacity=1 ][line width=2.25]    (256.98,271.17) -- (263.06,218.48) ;
\draw [color={rgb, 255:red, 245; green, 166; blue, 35 }  ,draw opacity=1 ][line width=2.25]    (263.06,218.48) .. controls (265.52,198.87) and (287.98,197.21) .. (310.15,197.33) ;
\draw [color={rgb, 255:red, 245; green, 166; blue, 35 }  ,draw opacity=1 ][line width=2.25]    (309.5,197.33) .. controls (321.7,197.21) and (354.96,197.33) .. (355.23,224.7) ;

\draw (270.63,237.94) node [anchor=north west][inner sep=0.75pt]  [font=\scriptsize] [align=left] {surrogate curve};
\draw (155.49,152.79) node [anchor=north west][inner sep=0.75pt]   [align=left] {2.b};
\draw (212.94,216.34) node [anchor=north west][inner sep=0.75pt]   [align=left] {3};
\draw (390.4,219.26) node [anchor=north west][inner sep=0.75pt]   [align=left] {4};
\draw (87.38,324.89) node [anchor=north west][inner sep=0.75pt]   [align=left] {6};
\draw (556.45,219.99) node [anchor=north west][inner sep=0.75pt]   [align=left] {7};
\draw (30.85,46.62) node [anchor=north west][inner sep=0.75pt]   [align=left] {update};
\draw (243.44,207.01) node [anchor=north west][inner sep=0.75pt]    {$\sigma $};
\draw (332.46,273.91) node [anchor=north west][inner sep=0.75pt]    {$\varepsilon $};
\draw (138.31,323.83) node [anchor=north west][inner sep=0.75pt]   [align=left] {iterate until MAE $<$ threshold, max iterations = $\displaystyle i_{M}$ };
\draw (171.38,45.89) node [anchor=north west][inner sep=0.75pt]   [align=left] {1};
\draw (102.91,153.26) node [anchor=north west][inner sep=0.75pt]   [align=left] {2.a};
\draw (61.66,113.95) node [anchor=north west][inner sep=0.75pt]  [font=\small] [align=left] {$\displaystyle n$ initial training points};
\draw (492.76,329.6) node [anchor=north west][inner sep=0.75pt]  [font=\small,color={rgb, 255:red, 208; green, 2; blue, 27 }  ,opacity=1 ] [align=left] {\begin{minipage}[lt]{101.17pt}\setlength\topsep{0pt}
\begin{center}
\textbf{Bayesian Optimization}
\end{center}

\end{minipage}};
\draw (430.13,194.91) node [anchor=north west][inner sep=0.75pt]  [font=\scriptsize] [align=left] {\begin{minipage}[lt]{73.68pt}\setlength\topsep{0pt}
\begin{center}
\textbf{Acquisition Function}\\\&\\\textbf{Loss Function}
\end{center}

\end{minipage}};
\draw (514.86,115.39) node [anchor=north west][inner sep=0.75pt]    {$\varepsilon $};
\draw (413.87,52.29) node [anchor=north west][inner sep=0.75pt]    {$\sigma $};
\draw (445.35,83.84) node [anchor=north west][inner sep=0.75pt]  [font=\scriptsize] [align=left] {experimental curve};
\draw (104.19,225) node [anchor=north west][inner sep=0.75pt]  [font=\footnotesize] [align=left] {\begin{minipage}[lt]{62.12pt}\setlength\topsep{0pt}
\begin{center}
\textbf{GP}\\(FEM surrogate)
\end{center}

\end{minipage}};
\draw    (94.24,55) -- (163.24,55) -- (163.24,85) -- (94.24,85) -- cycle  ;
\draw (97.24,59) node [anchor=north west][inner sep=0.75pt]  [font=\large] [align=left] {$\displaystyle \varepsilon _{N} ,\ f_{N}$};
\draw (460.45,149.99) node [anchor=north west][inner sep=0.75pt]   [align=left] {5};
\draw (598,235.25) node [anchor=north west][inner sep=0.75pt]  [color={rgb, 255:red, 0; green, 0; blue, 0 }  ,opacity=1 ] [align=left] {\textbf{END}};
\draw (268.28,104.89) node [anchor=north west][inner sep=0.75pt]  [font=\small] [align=left] { $\displaystyle i$ \ training points};
\draw (315.9,64.59) node [anchor=north west][inner sep=0.75pt]   [align=left] {\begin{minipage}[lt]{24.25pt}\setlength\topsep{0pt}
\begin{center}
\textbf{FEM}
\end{center}

\end{minipage}};
\draw (290.26,49.72) node [anchor=north west][inner sep=0.75pt]  [rotate=-359.71] [align=left] {u};
\draw (281,127) node [anchor=north west][inner sep=0.75pt]   [align=left] {$\displaystyle i$=0...$\displaystyle i_{M}$};

\end{tikzpicture}
    \caption{Summary diagram of the steps for identifying the parameters of the GTN model.}
    \label{fig:scheme_process}
\end{figure}
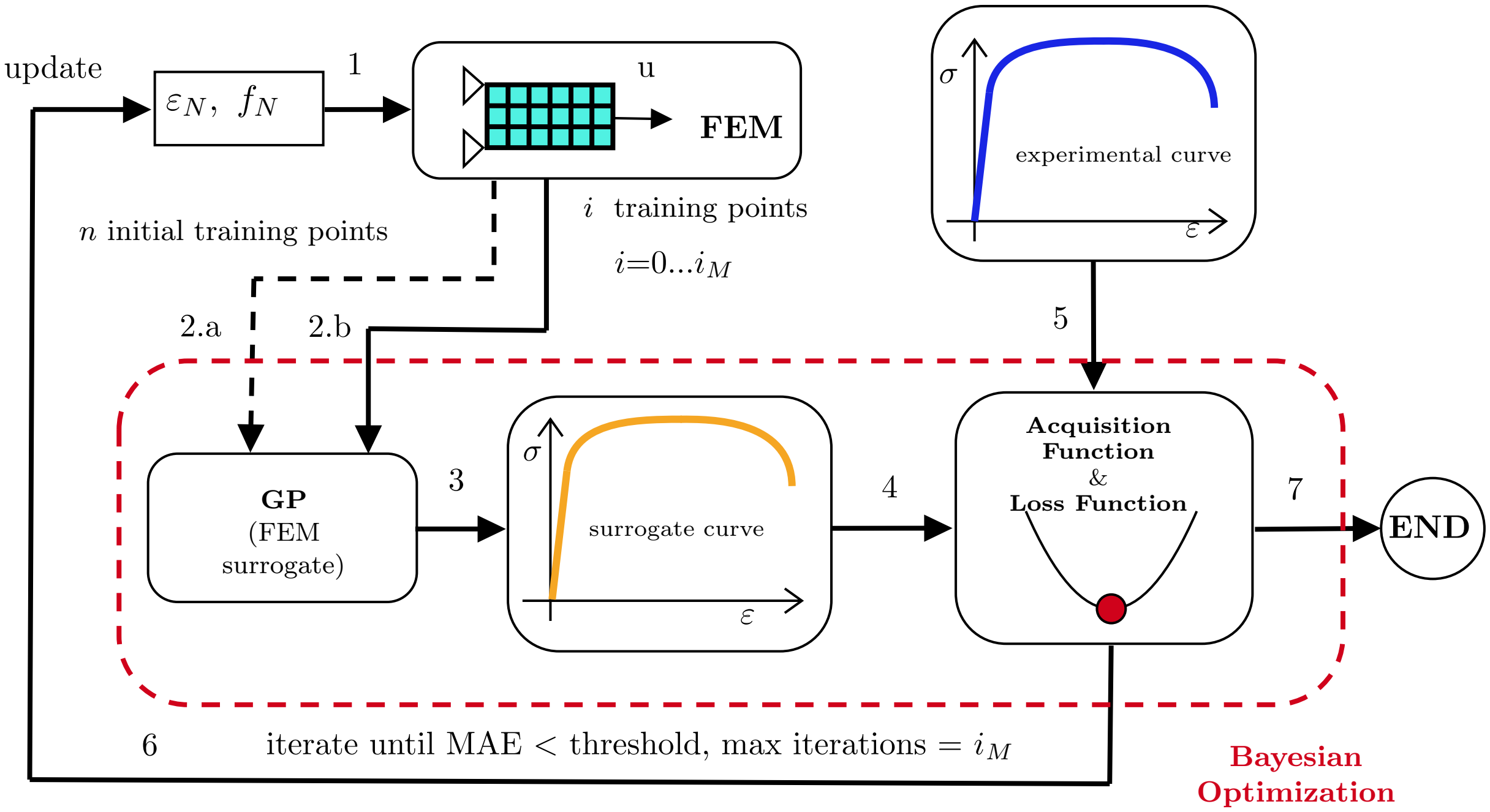

Once a smooth representation of the loss function and of its variance have been constructed, the acquisition function is defined using the UCB criterion ($\beta=2.5$), which combines the predictive mean and variance in a straightforward algebraic form. The minimum of this acquisition function is then sought using a gradient-based method. For this paper the limited-memory  Broyden–Fletcher–Goldfarb–Shanno algorithm (L-BFGS) is employed \cite{Liu1989}. The new point identified in the  ($\varepsilon_\textup{N}$, $f_\textup{N}$) plane is simulated by the FE, the GP is retrained with the additional data, and the process is repeated iteratively. This procedure continues until the minimizer of the acquisition function satisfies a convergence criterion. Although there is no formal guarantee that this local minimum corresponds to the global one, we empirically obtain very good estimates with a relatively small number of iterations, as detailed in Section. \ref{GTN_ident_sec}.
 The entire process can be schematized as depicted in Fig. \ref{fig:scheme_process}, where the various steps are enumerated. Specifically, in Fig. \ref{fig:scheme_process}:
\begin{enumerate}
    \item A preliminary set of FE simulations is carried out using selected pairs of parameters $(\varepsilon_\textup{N}, f_\textup{N})$.  
    \item The outcomes of these simulations, specifically the stress discrepancies between the reference curve and the simulated ones, are used to train the GP regression model:  
    \begin{enumerate}
        \item initially, with the results obtained from the simulations in step 1;  
        \item subsequently, adding the results of new simulations corresponding to the parameter pairs $(\varepsilon_\textup{N}, f_\textup{N})$ identified by minimizing the acquisition function (step 6).  
    \end{enumerate}
    \item Once trained, the GP regression provides a surrogate of the tensile curve, providing both the mean and variance for parameter pairs $(\varepsilon_\textup{N}, f_\textup{N})$ not yet simulated with FE.  
    \item The curves predicted by the GP must be compared with the relevant experimental test.
    \item The experimental curve is then employed to compute the loss function, defined as the MAE between a predicted curve and the experimental one.
    \item The mean and variance of the loss function are estimated from the GP using quasi-Monte Carlo sampling with reparameterization. Based on these estimates, the acquisition function is constructed using the UCB criterion, and its minimum is determined in the $(\varepsilon_\textup{N}, f_\textup{N})$ space with L-BFGS algorithm. The newly identified parameter pair is then used to perform an additional FE simulation, enriching the number of the training points and improving the GP’s accuracy.  
    \item The simulation is carried out until a prescribed convergence criterion is satisfied. Since the proposed methodology exploits the results obtained for the lowest values of ${C}_\textup{d}$ for subsequent ones, imposing a fixed number of iterations for each case would be inefficient and of limited usefulness. 
For this reason, a common threshold value of the MAE is adopted for all ${C}_\textup{d}$ levels, together with a maximum number of iterations $i_M$. 
The introduction of this constraint on the number of iterations is necessary because, for certain values of ${C}_\textup{d}$ and the specific parameter range discretization, the target MAE may not be numerically achieved. 
In such cases, the limit on $i_M$ prevents unnecessary iterations that do not lead to a meaningful improvement of the results. 
As discussed in Section~\ref{sec_comp_benef}, a further advantage of the proposed approach is the flexibility to arbitrarily adjust both the MAE threshold and the maximum number of iterations $i_M$.

\end{enumerate}
The results of the process illustrated in Fig. \ref{fig:scheme_process} are shown in Section \ref{GTN_ident_sec}.

\section{Results \& Discussion}
\label{R&D}
\subsection{Experimental tests }
\label{Tests_exp}
\begin{figure}[!ht]
\centering
\includegraphics[width=0.6\textwidth]{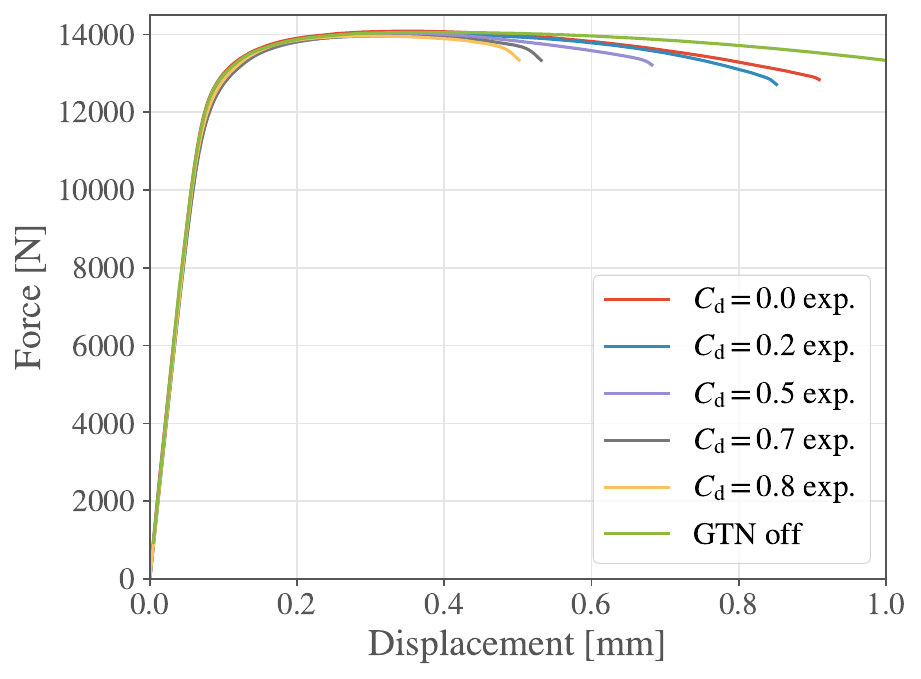}
\caption{Experimental curves and FE simulation conducted without using GTN model.}
\label{Fig:exp_curves} 
\end{figure}

\begin{figure}[!ht]
\centering
\includegraphics[width=0.6\textwidth]{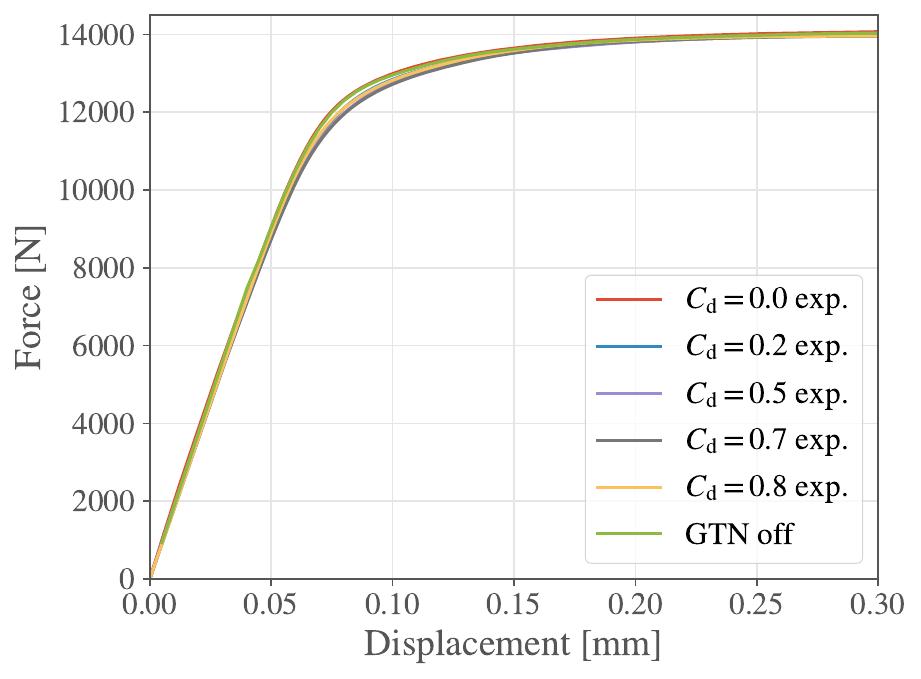}
\caption{Focus on the initial part of the tensile curve.}
\label{Fig:focus_exp_curves} 
\end{figure}

\begin{figure}[!ht]
\centering
\includegraphics[width=0.6\textwidth]{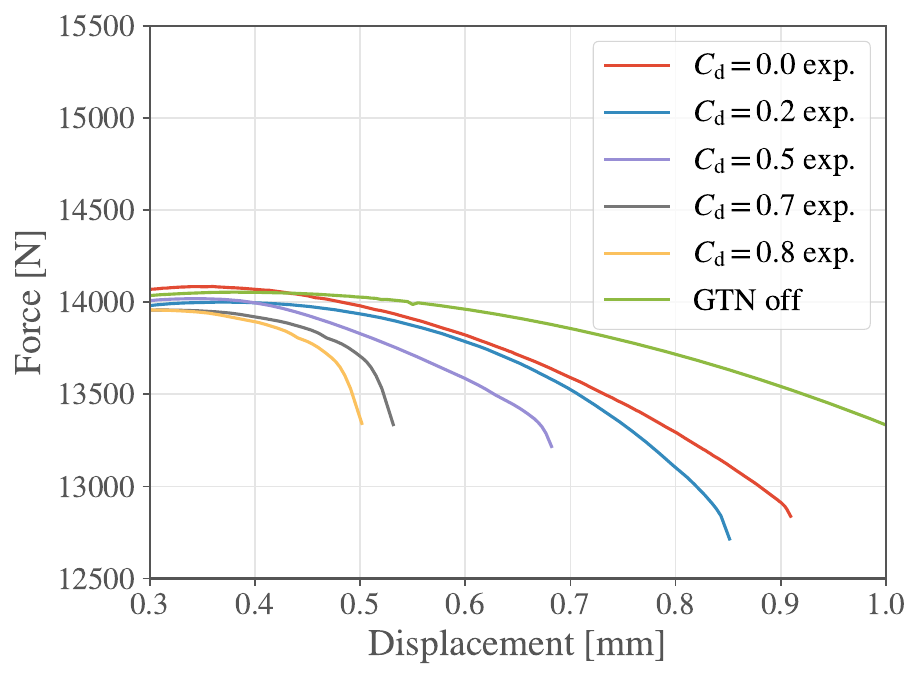}
\caption{Post-necking material behaviour at different hydrogen concentration.}
\label{Fig:postneck_exp_curves} 
\end{figure}

The experimental tests conducted for the five different $C_\textup{d}$ are shown in Fig. \ref{Fig:exp_curves}. In addition to the experimental tests, the engineering force–displacement curve obtained from the FE model without incorporating the GTN formulation---named ``GTN off''---is also reported. This is the so-called ``reference-curve'' used for reproducing the predicted curve, mentioned in Section \ref{Ident_mach_learn}.
As evidenced by the discrepancy between the curve obtained without the GTN model and the experimental results, the introduction of a void nucleation model in the plastic regime is essential to achieve a realistic reproduction of the tensile response. As shown in Fig. \ref{Fig:focus_exp_curves}, all experimental curves overlap in the range between 0 and 0.30 mm, taking into account the inherent variability of the material.
As previously noted, the GTN model is active in this phase as well. However, the present tests suggest that, for the conducted tests, the strength properties are only marginally influenced by HE, while its effects are more evident in parameters such as elongation at fracture.  For higher values of  $C_\textup{d}$, however, the material becomes significantly more brittle and may fracture already in the elastic regime \cite{Aiello2023}. 
The investigated range of $C_\textup{d}$ values is of practical relevance. It is important to note that the Hydrogen Embrittlement Index (HEI) quantifies the relative reduction of a given material property—such as fracture strain—caused by HE \cite{Aiello2023,Zhao2021,Tao2023, Michalska2014, Alvarez2023}. For the material considered here, a $C_\textup{d}$ value of 0.8 corresponds to an HEI of approximately 0.90 \cite{Aiello2023}, indicating a 90\% decrease in local maximum principal strain at failure. In engineering practice, such a drastic reduction is unrealistic, and the critical HEI, which corresponds to a “non-suitability” point, is lower. Furthermore,  Fig. \ref{Fig:postneck_exp_curves} shows that the void coalescence stage—characterized by the sharp change in the slope of the curve—represents only a negligible portion of the overall curve and justifies the choice of neglecting it in the GTN model.
The main results of the tensile tests are summarized in Table \ref{tab:result_tensile_tests}, where $A$ is the elongation at fracture and $Z$ the reduction of area of the specimen.

\begin{table}[h]
\centering
\caption{Results of tensile tests at different hydrogen concentration.}
\label{tab:result_tensile_tests}
\begin{tabular}{cccccccccccccc}
\hline
 ID  & Rp$_{02}$ (MPa)  & UTS (MPa) & A ($\%$) & Z ($\%$) \\
\hline
 A & 1370 & 1584 &  9.4  &  35.8 \\
 B & 1360 & 1560 &  8.5 &  34.7 \\
 C & 1330 & 1550 &  7.0 &  20.7  \\
 D &1330 & 1550 &  5.5 &  14.5  \\
 E & 1350 & 1540 &  5.2 &  14.3  \\
\hline
\end{tabular}
\end{table}
Table \ref{tab:result_tensile_tests} shows quantitatively that the reduction in strength properties is negligible, whereas the variation is more pronounced for ductility-related parameters, such as elongation at fracture and reduction in area.
The experimental curves of the V-notched specimen will be shown in Section \ref{Validation}.

\subsection{Identifications}
\label{sec_identification}

\subsubsection{Elastic-plastic parameters}
Regarding the elastic regime, the Young modulus was determined from the engineering stress-engineering strain curve and is:
\begin{equation}
    E = \SI{206}{\giga\pascal}.
\end{equation}
For the plastic regime, the unknown parameters of the Legendre polynomials were identified by fitting the true stress–true strain data up to the onset of necking. Since all curves coincide before necking (see Fig. \ref{Fig:focus_exp_curves}), the experimental data corresponding to the material unaffected by hydrogen embrittlement (i.e. $C_\textup{d}=0.0$) were used.
In the Legendre polynomial–based identification procedure, polynomials up to degree 90 were utilized to enhance the fidelity of the experimental curve reconstruction, with the additional constraints of monotonicity and negative concavity imposed to ensure physical consistency with standard tensile test behavior. The polynomial coefficients were determined through a classical constrained least squares optimization that minimized the deviation from experimental data.
The true stress values were then implemented in ANSYS using a multi-linear isotropic hardening model.

\subsubsection{GTN parameters}
\label{GTN_ident_sec}
Once the Bayesian framework for identifying the parameters of the GTN model has been established and numerically implemented, it becomes necessary to define the maximum number of iterations and/or the minimum acceptable loss for each value of $C_\textup{d}$. Since each new FE simulation is launched by the BO process, the GP estimate becomes progressively more accurate and consequently, for subsequent $C_\textup{d}$ values, the number of iterations required to achieve a good representation of the curve decreases. Therefore, adopting a fixed number of iterations would not be computationally efficient. The chosen strategy is to define a threshold loss value of 10 N (arbitrary and adjustable): when the current loss falls below this threshold, the iteration for that specific $C_\textup{d}$ is terminated and the process proceeds to the next value. It will be shown in Section~\ref{sec_comp_benef} that this loss threshold is satisfactory and that the number of iterations decreases significantly after the first case, thus reducing computational time. The purpose of this work is not to present parameter pairs capable of reproducing the experimental curves with extreme accuracy—since these can evidently be obtained by training the GP with the full set of 100 tests and performing many iterations for each $C_\textup{d}$—but rather to propose a framework that enables the identification of parameters that are comparably accurate to the “optimal” ones while requiring a significantly smaller number of FE simulations, and that remains valid across all examined $C_\textup{d}$ values.

The value of $\varepsilon_0$ is defined as the strain at which the simulated curve deviates from the experimental one by a precise number, defined as $E_0$. Given the chosen threshold value, it is advisable to keep the value of $E_0$ between $0$ and $10$ N in order to achieve an accurate representation of the experimental curve. A value of $E_0$ that is too low would cause the GP to learn portions of the experimental curve that are not significantly affected by HE, requiring a finer discretization of the interval between $\varepsilon_0$ and the fracture strain. Conversely, an excessively high value of $E_0$ would lead to an experimental curve characterized by a large initial error, thereby compromising the accuracy of the simulated curve. A value of $E_0 = 10 $ N has been chosen. 

\begin{figure}[!ht]
\centering
\includegraphics[width=0.6\textwidth]{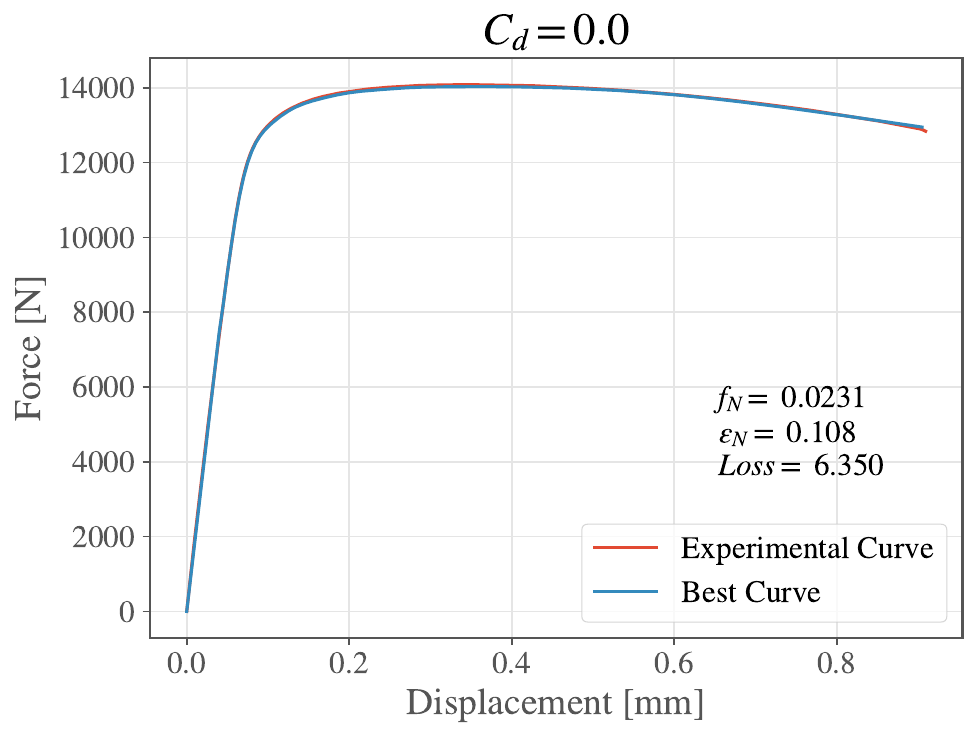}
\caption{Comparison between experimental curve and best simulated curve for C$_\textup{d}=0.0$. }
\label{fig:exp_cd0} 
\end{figure}

\begin{figure}[h]
    \centering
    \begin{minipage}{0.45\textwidth}
        \centering
        \includegraphics[width=\linewidth]{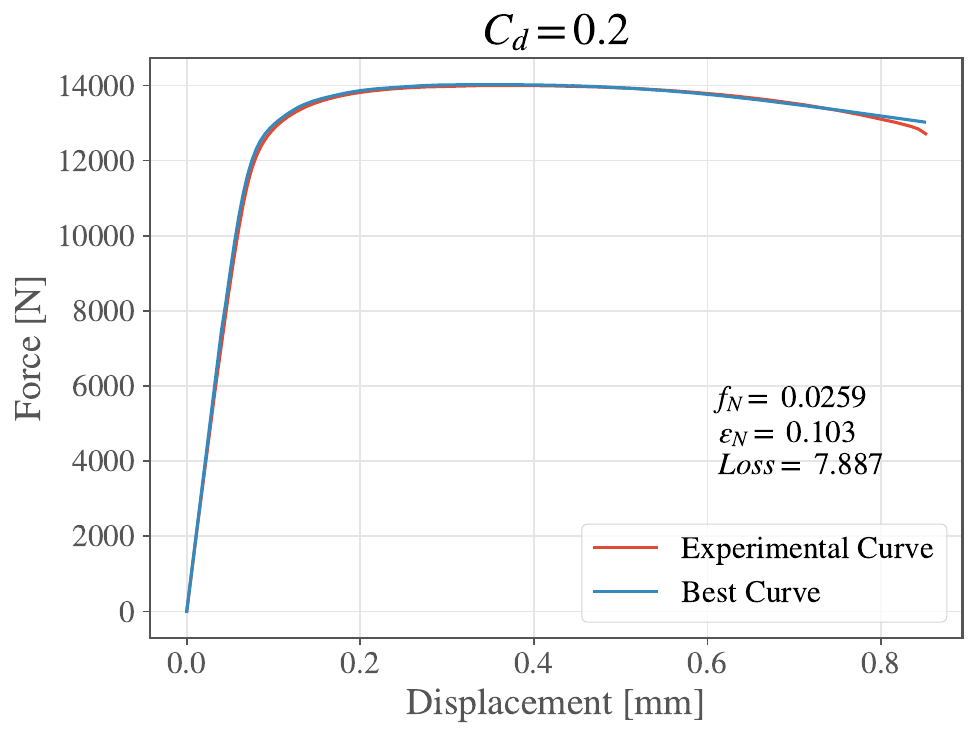}
        \\(a)
    \end{minipage}
    \hfill
    \begin{minipage}{0.45\textwidth}
        \centering
        \includegraphics[width=\linewidth]{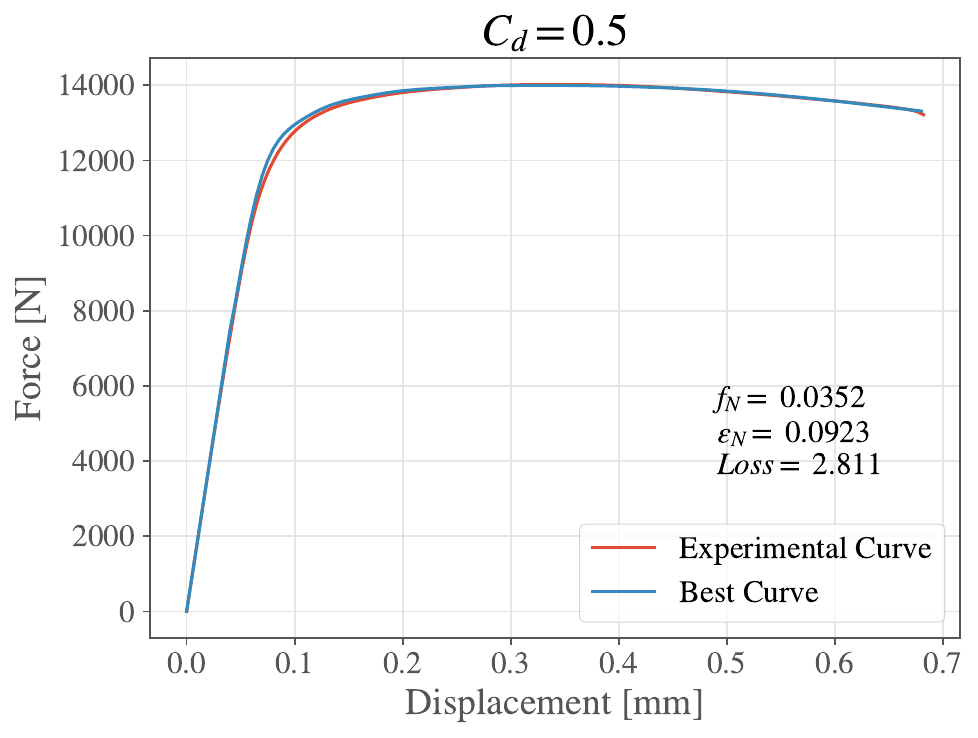}
        \\(b)
    \end{minipage}

    \vspace{0.3cm} 

    \begin{minipage}{0.45\textwidth}
        \centering
        \includegraphics[width=\linewidth]{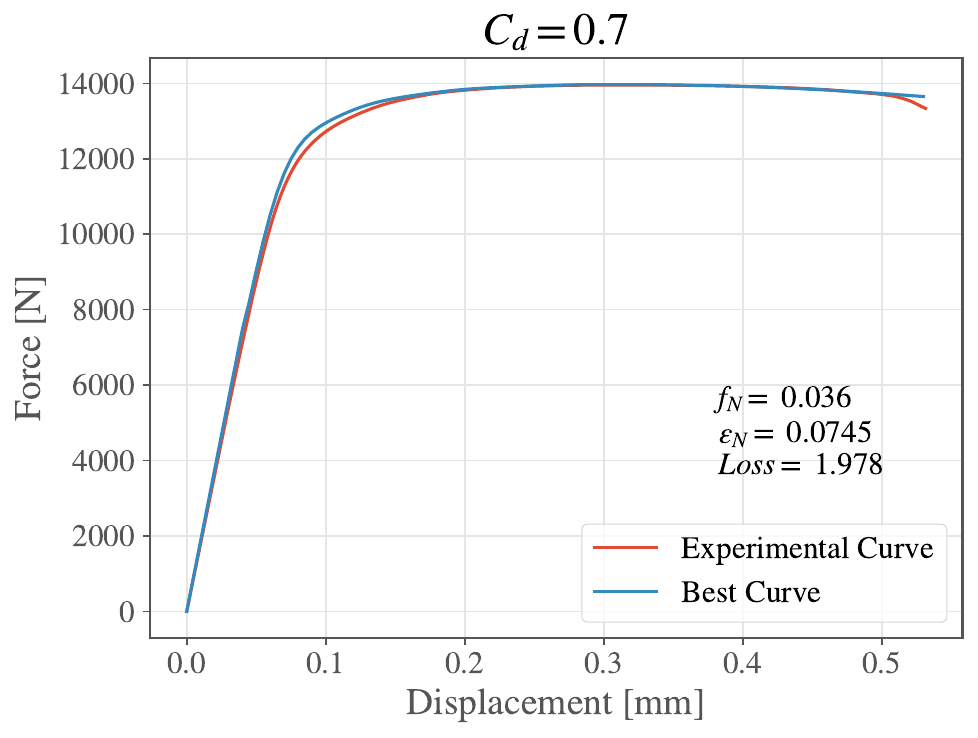}
        \\(c)
    \end{minipage}
    \hfill
    \begin{minipage}{0.45\textwidth}
        \centering
        \includegraphics[width=\linewidth]{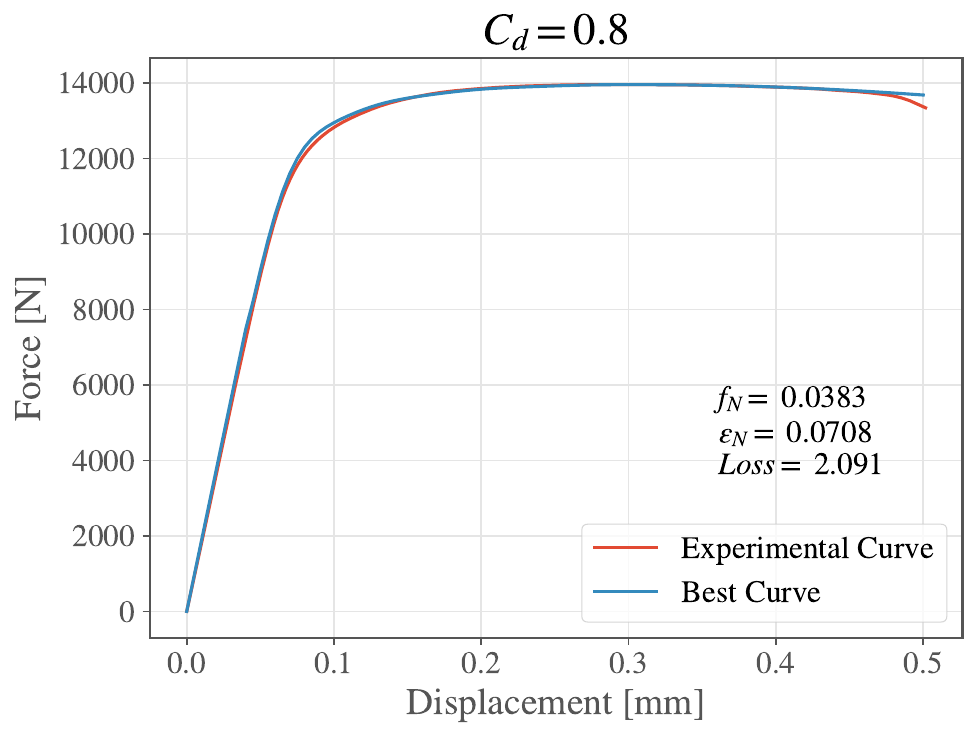}
        \\(d)
    \end{minipage}

    \caption{Comparison between experimental curves and best simulated curves for C$_\textup{d}=0.2$ (a),  C$_\textup{d}=0.5$ (b),  C$_\textup{d}=0.7$ (c) and  C$_\textup{d}=0.8$ (d).}
    \label{fig:exp_cd_various}
\end{figure}

This section presents the optimal results and parameters of the GTN model, obtained by training the GP using the complete database of 100 simulations and performing 10 iterations for each value of $C_\textup{d}$.  The purpose of this analysis is to highlight the best achievable parameters when computational cost is not a constraint. Conversely, in Section~\ref{sec_comp_benef}, it will be demonstrated that starting from an initial database of only five parameter pairs—randomly selected from the full set of 100—yields results that are very close to the optimal ones, while still providing an equally accurate representation of the experimental curves.
Fig. \ref{fig:exp_cd0} shows that the simulated curve reproduces the descending part of the tensile response with high accuracy. Fig. \ref{fig:exp_cd_various}, instead, presents the four experimental curves for  $C_\textup{d}$ values greater than zero, along with the corresponding predictions obtained within the 10iterations.

\begin{figure}[!ht]
\centering
\includegraphics[width=0.6\textwidth]{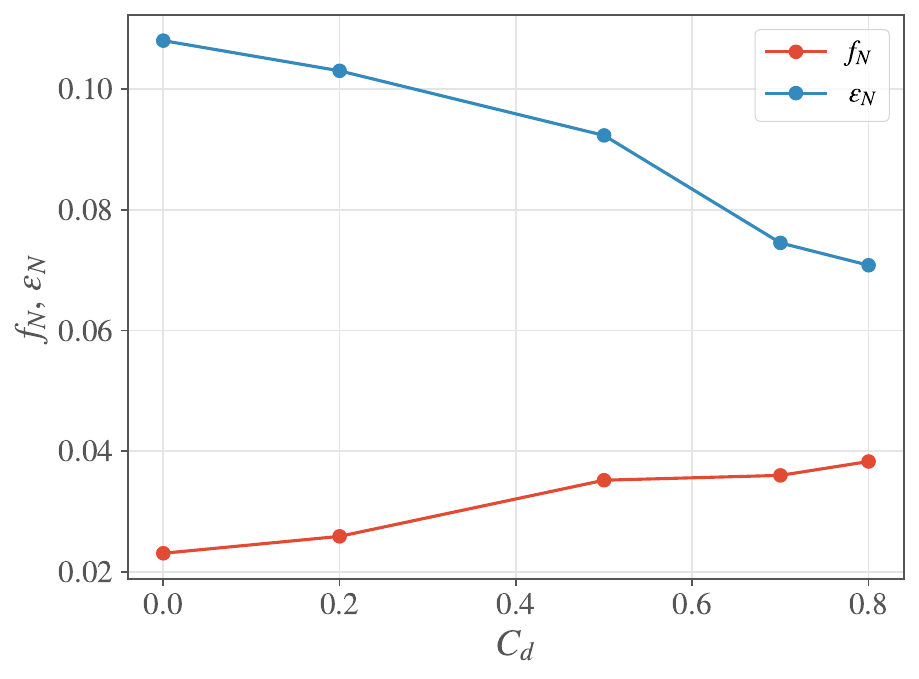}
\caption{Trend of GTN model parameters $f_\textup{N}$ and  $\varepsilon_\textup{N}$ with hydrogen concentration $C_\textup{d}$.}
\label{fig:fn_en_trend} 
\end{figure}

In Fig. \ref{fig:fn_en_trend} the evolution of the parameters as a function of $C_\textup{d}$ is depicted. These two parameters exhibit opposite trends, yet both contribute to the premature failure of the component. From Eq. \ref{fnu}, it is evident that the void nucleation rate is directly proportional to the voids volume fraction $f_N$, implying that an increase of this parameter accelerates the accumulation of ductile plastic damage.
The parameter $\varepsilon_N$, which appears in the exponential term in  Eq. \ref{fnu}, represents the average equivalent plastic strain at which the Gaussian attains its maximum value. A decrease in $\varepsilon_N$ with increasing $C_\textup{d}$ implies that the peak of nucleation occurs at lower strain levels, thereby promoting earlier void formation and consequently greater material damage. 

These observed trends are physically consistent, as they capture the progressive degradation induced by HE with increasing $C_\textup{d}$. Moreover, the obtained data can be fitted or interpolated to estimate the GTN model parameters for $C_\textup{d}$ values between 0.0 and 0.8, or even extrapolated to higher values. It should be noted, however, that at higher $C_\textup{d}$ both the yield strength and UTS are significantly reduced and the assumption that the curves coincide before necking is no longer valid.

All the GTN model parameters are reported in Table \ref{tab:GTN_all_param}.

\begin{table}[!ht]
\centering
\caption{GTN model parameters identified. The trends are depicted in Fig. \ref{fig:fn_en_trend}.}
\label{tab:GTN_all_param}
\begin{tabular}{ccccccccc}
\hline
 $C_\textup{d}$  & $f_\textup{N}$ & $\varepsilon_\textup{N}$& $S_\textup{N}$ & $f_0$  & $q_1$ & $q_2$ & $q_3$ & Loss (N)  \\
\hline
 0.0  & 0.0231 & 0.108 & 0.05 & 0  & 1 & 1.5 & 2.25 & 6.35 \\
 0.2  & 0.0259 & 0.103 & 0.05 & 0  & 1 & 1.5 & 2.25 & 7.89 \\
 0.5  & 0.0352 & 0.0923  & 0.05 & 0  & 1 & 1.5 & 2.25 & 2.811  \\
 0.7  & 0.0360 & 0.0745  & 0.05 & 0  & 1 & 1.5 & 2.25 & 1.978 \\
 0.8  & 0.0383 & 0.0708  & 0.05 & 0  & 1 & 1.5 & 2.25 & 2.091  \\
\hline
\end{tabular}
\end{table}

\subsection{Computational analysis}
\label{sec_comp_benef}
Generating a database of 100 simulations is time-consuming and was therefore performed only to obtain results that can be considered asymptotic. In practice, it is shown thet a much smaller database—consisting of five initial simulations with parameters randomly selected from the original grid of 100—is sufficient. The test is conducted six times and each test is identified by its ID, as reported in Table~\ref{tab:ID_par_pairs}. Each simulation is performed using the MAE as the loss function. The maximum number of iterations for each $C_\textup{d}$ is set to 10, and the process stops once the current loss falls below 10~N, after which the next $C_\textup{d}$ value is analyzed.
Table~\ref{tab:result_param_pairs} summarizes the optimal pairs of parameters obtained for each starting ID. 

\begin{table}[!ht]
\centering
\caption{ID assigned to the initial five parameter pairs employed.}
\label{tab:ID_par_pairs}
\begin{tabular}{cc}
\hline
 Initial parameter pairs ($f_\textup{N}$, $\varepsilon_\textup{N}$)&  ID  \\
\hline
(0.072, 0.113) (0.041, 0.178) (0.018, 0.005) (0.064, 0.027) (0.033, 0.048)   & S1\\
(0.057, 0.157) (0.033, 0.178) (0.041, 0.135) (0.041, 0.092) (0.026, 0.200)   & S2\\
(0.080, 0.092) (0.026, 0.070) (0.072, 0.048) (0.033, 0.048) (0.064, 0.092)   & S3\\
(0.080, 0.005) (0.049, 0.048) (0.057, 0.135) (0.049, 0.157) (0.033, 0.178)   & S4\\
(0.057, 0.092) (0.041, 0.178) (0.072, 0.092) (0.072, 0.070) (0.033, 0.070)   & S5\\
(0.026, 0.200) (0.010, 0.200) (0.033, 0.200) (0.026, 0.113) (0.064, 0.092)   & S6\\
\hline
\end{tabular}
\end{table}

\begin{table}[!ht]
\centering
\caption{Best value of ($f_\textup{N}$, $\varepsilon_\textup{N}$) obtained for the different initial parameter pairs.}
\label{tab:result_param_pairs}
\begin{tabular}{ccccccc}
\hline
 $C_\textup{d}$ & S1& S2& S3& S4& S5 & S6\\
 \hline
 0.0 & (0.030, 0.133)&(0.024, 0.101) &(0.030, 0.129)&(0.029, 0.131)& (0.026, 0.140)& (0.026,0.113)\\
 0.2 & (0.032, 0.120)&(0.027, 0.101)&(0.033, 0.121)&(0.030, 0.106)& (0.037, 0.119)&  (0.029,0.106)\\
 0.5 & (0.033, 0.085)&(0.033, 0.080) &(0.037, 0.091)&(0.046, 0.104)& (0.037, 0.097)& (0.035,0.092)\\
 0.7 & (0.048, 0.084)&(0.047, 0.080) &(0.047, 0.082)&(0.046, 0.087)& (0.049, 0.087)& (0.055,0.089)\\
 0.8& (0.048, 0.084)&(0.048, 0.080) &(0.052, 0.082)&(0.050, 0.083)& (0.055, 0.085)& (0.060,0.087)\\
 \hline
\end{tabular}
\end{table}

\begin{figure}[!ht]
\centering
\includegraphics[width=0.6\textwidth]{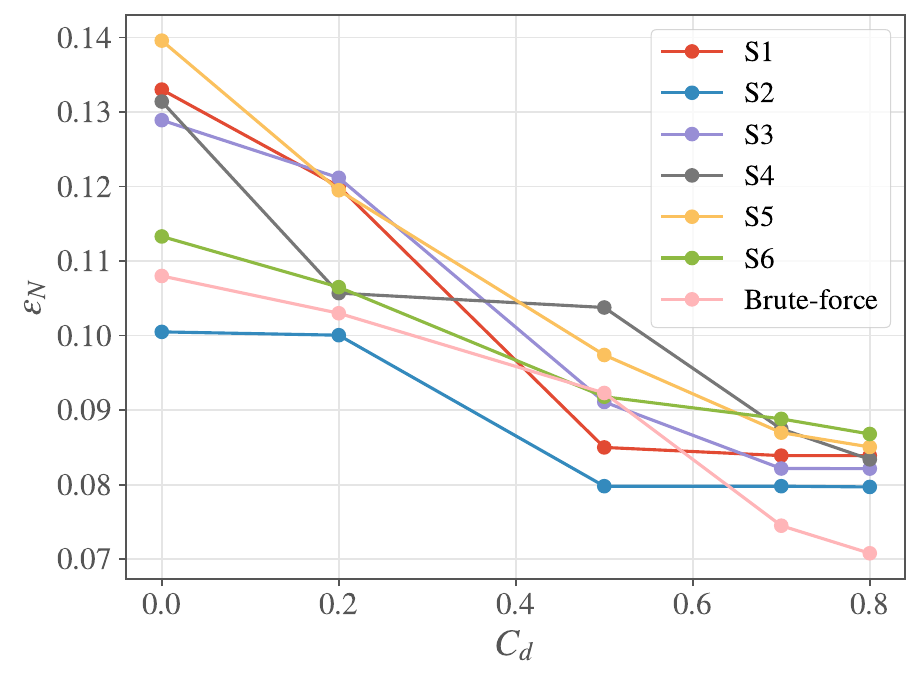}
\caption{Trend of $\varepsilon_\textup{N}$ with hydrogen concentration $C_\textup{d}$ for the six groups tested and the ``Brute-force''.}
\label{Fig:trend_eN_all} 
\end{figure}

\begin{figure}[!ht]
\centering
\includegraphics[width=0.6\textwidth]{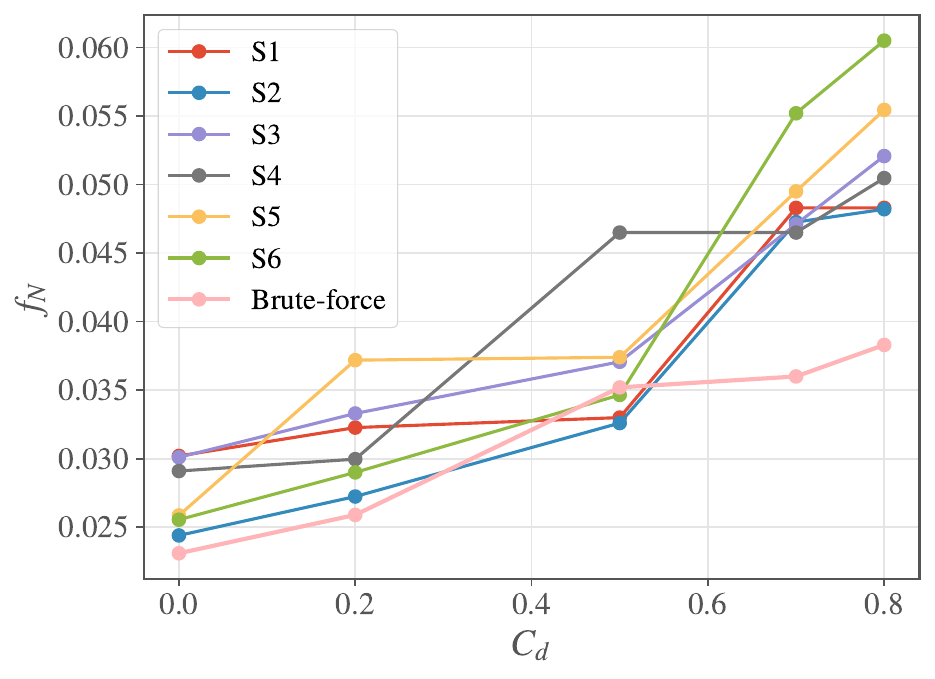}
\caption{Trend of  $f_\textup{N}$ with hydrogen concentration $C_\textup{d}$ for the six groups tested and the ``Brute-force''.}
\label{Fig:trend_fN_all} 
\end{figure}

Fig.\ref{Fig:trend_eN_all} and Fig.\ref{Fig:trend_fN_all} illustrate the evolution of the Gurson parameters with  $C_\textup{d}$ for the six simulations performed, as well as for the reference case obtained using the database of 100 simulations and 10 iterations, here defined as ``Brute-force''. The identified parameters are generally distributed around the optimal (but more computationally expensive) solution, with the exception of group BB, whose parameters for $C_\textup{d} = 0.7$ and $C_\textup{d} = 0.8$ deviate from the overall trend.

\begin{figure}[!ht]
\centering
\includegraphics[width=0.6\textwidth]{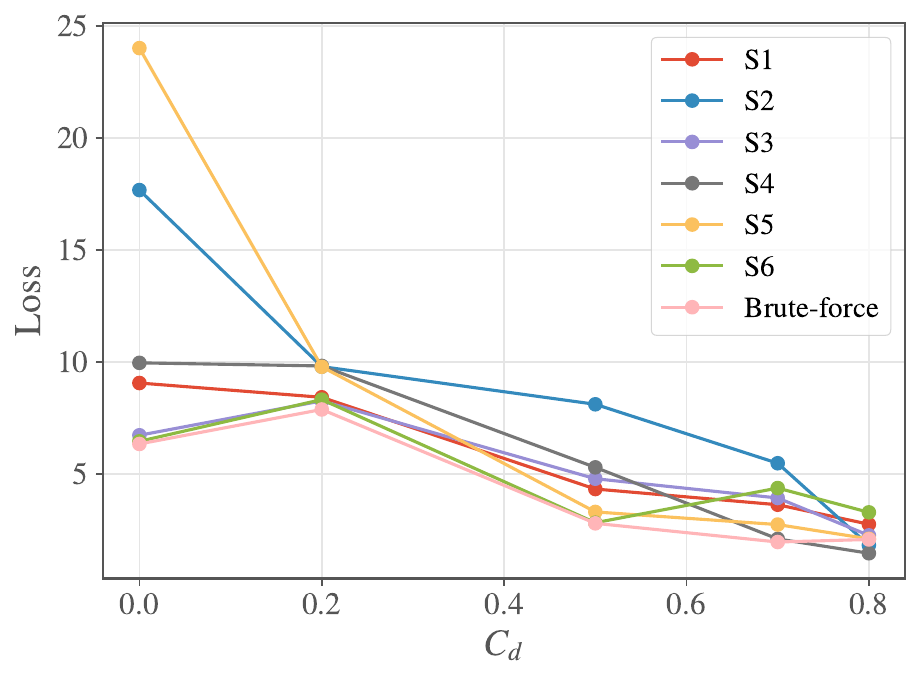}
\caption{Trend of Loss with hydrogen concentration $C_\textup{d}$ for the six groups tested and the ``Brute-force''. }
\label{Fig:trend_loss_all} 
\end{figure}

\begin{figure}[!ht]
\centering
\includegraphics[width=0.6\textwidth]{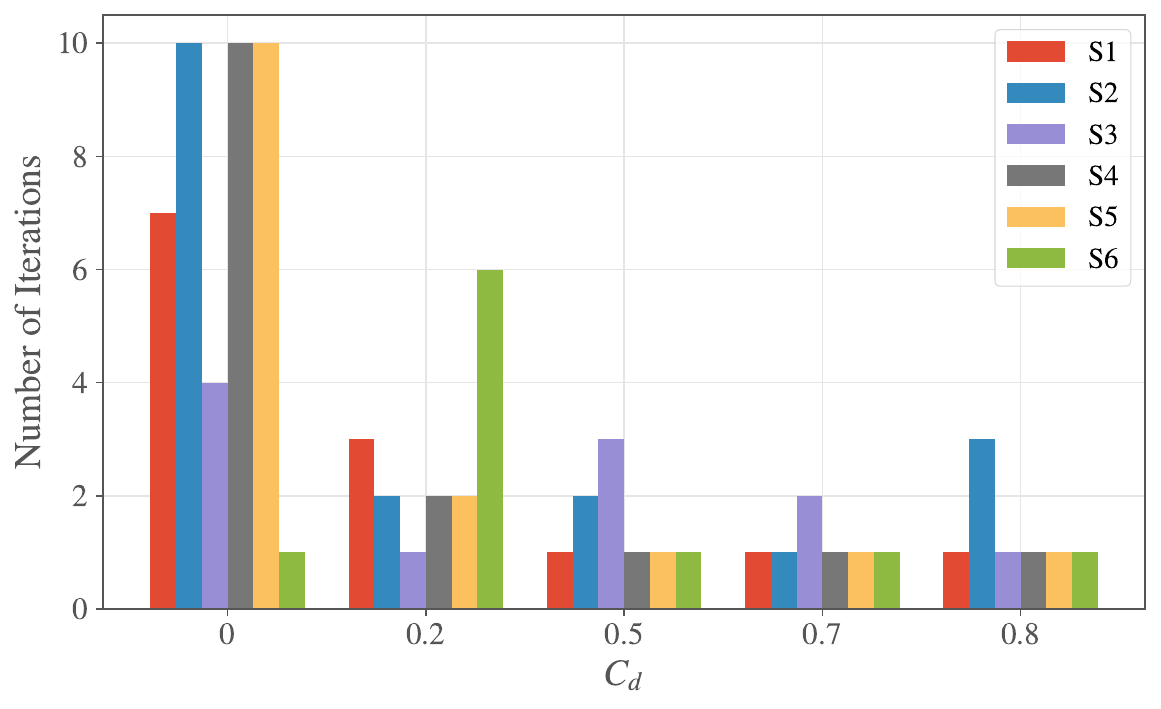}
\caption{Trend of number of iterations with hydrogen concentration $C_\textup{d}$ for the six groups tested.}
\label{Fig:trend_iter_all} 
\end{figure}

Fig. \ref{Fig:trend_loss_all} shows the variation of the loss with $C_\textup{d}$ for the six groups analyzed and for the optimal solution. In the EE group, the final loss at $C_\textup{d}=0.0$ is notably high, exceeding 10 N, while in the S2 group, the loss at $C_\textup{d}=0.7$ is generally higher than the trend. In the first case, the method was unable to identify a parameter pair that reduced the loss below 10 N within the maximum of 10 iterations. In the second case, the method reached a loss below the threshold in a single iteration (see Fig. \ref{Fig:trend_iter_all}), but the resulting curve may not accurately reproduce the experimental behavior. 

Both issues can be easily mitigated by imposing a lower loss threshold and increasing the maximum number of iterations. However, it should be noted that, for certain $C_\textup{d}$ values, the specified loss threshold may remain unattainable even when the number of iterations is significantly increased simply due to the inherent model error that separates the experimental behavior from the theoretical model.

Fig.~\ref{Fig:trend_iter_all} shows, as initially expected, that the number of iterations required to achieve the target loss decreases sharply after the first value of $C_\textup{d}$. This behavior arises because all previously performed simulations are utilized to train the GP. In contrast, with other optimization methods, the procedure would restart for each new $C_\textup{d}$ value, resulting in a substantially higher number of iterations. It is worth noting that for $C_\textup{d}$ values greater than 0.2, the number of required iterations is essentially one. By summing the number of iterations for each $C_\textup{d}$ across all groups, the average number of iterations is approximately 13, to which the initial 5 training simulations for the GP must be added. This total is considerably lower than the 100 simulations required for the ``Brute-force'' case, while the loss values obtained for the six tests, as shown in Fig.~\ref{Fig:trend_loss_all}, remain remarkably close to the optimal results. It can also be observed that, for $C_\textup{d} = 0.8$, the loss obtained for simulation~S4 is even lower than that achieved by the ``brute-force'' approach.  This result is made possible by the fact that each simulation benefits from the information provided by the previously performed ones.
The plots comparing the simulated and experimental results for all simulations of the six initial groups are presented in Section \ref{Suppl_mat}, together with the summary tables reporting the loss value and the number of iterations corresponding to each $C_\textup{d}$ for each simulation.

Finally, although some simulations corresponding to certain parameter pairs do not perfectly reproduce the experimental response, it should be emphasized that the main objective of this work is to propose a fast and accurate framework for identifying GTN parameters, with the additional flexibility of defining the desired level of accuracy. In fact, the approach allows one to investigate not only the effect of increasing the number of initial training FE simulations, but also the influence of the maximum number of iterations for each $C_\textup{d}$ and the variation of the threshold loss. For the present study, the parameter pairs identified using five training simulations, a maximum of 10 iterations, and a threshold loss of 10~N can be regarded as satisfactory.

\subsection{Limitations and future developments}
\label{sec_lim_fut_devel}
The procedure described so far has been validated on smooth specimens, where $C_\textup{d}$ was evaluated as an average over the entire cross-section. In this context, its influence on the GTN model parameters was treated globally, i.e. uniformly across all elements of the FE model. However, for more complex geometries, it is well established that hydrogen concentration tends to accumulate in regions of high hydrostatic stress, typically at notches \cite{Tekkaya2025, Elmukashfi2020, Depover2019, Barrera2016}. Additionally, the kinetic of hydrogen egress should be carefully considered \cite{Aiello2023, Belardini2024}.
This phenomenon is particularly evident during tensile tests, where the stress field is non-uniform and hydrogen redistribution occurs accordingly. As a consequence, reproducing force–displacement curves for notched or otherwise non-uniform specimens becomes challenging, since $C_\textup{d}$ cannot be treated as a global parameter but must be considered locally. Addressing this issue would require the development and implementation of a dedicated hydrogen diffusion model within the elastic-plastic framework, enabling  varying material properties within the FE mesh. 

The implementation of parameters on the V-notched geometry, with various considerations and a proposal for improving the FE model for high value of $C_\textup{d}$, is described in Section \ref{Validation}.

For this reason, the present work is limited to proposing a mathematical procedure for identifying the unknown parameters of the GTN model in a computationally efficient manner, requiring only a small number of iterations. In this case study, Bayesian Optimization was employed to estimate a pair of parameters; however, the same approach can be readily extended to the identification of a larger set of parameters.

The advantages of this methodology are particularly evident when parameters must be identified for multiple $C_\textup{d}$ values. In fact, once the surrogate model has been trained during the identification of the parameters for the first $C_\textup{d}$ value, subsequent identifications become significantly faster due to the improved accuracy of the surrogate. Unlike purely gradient-based approaches, which must restart the process from scratch for each new case, the proposed method leverages the information accumulated in previous iterations, making it particularly efficient and advantageous when dealing with multiple $C_\textup{d}$ values.

Future developments will therefore include:  
\begin{itemize}
    \item defining an accurate H migration model based on the variation of the stress field within the component;
    \item validating both the proposed migration model and the identification of the GTN parameters, according to the methodology described in this article, on components with different and increasing notch severities;
    \item finally, validating the approach on real components employed in industrial sectors.
\end{itemize}

\subsection{Implementation on V-notched specimen}
\label{Validation}
In this section, the optimal Gurson parameters are implemented in the V-notched specimen geometry shown in Fig. \ref{fig_spec_Vnotch} to assess the capability of the GTN model, with constant parameters, to reproduce the elastic-plastic response of a complex geometry.

\begin{figure}[!ht]
    \centering
    \begin{minipage}{0.45\textwidth}
        \centering
        \includegraphics[width=\linewidth]{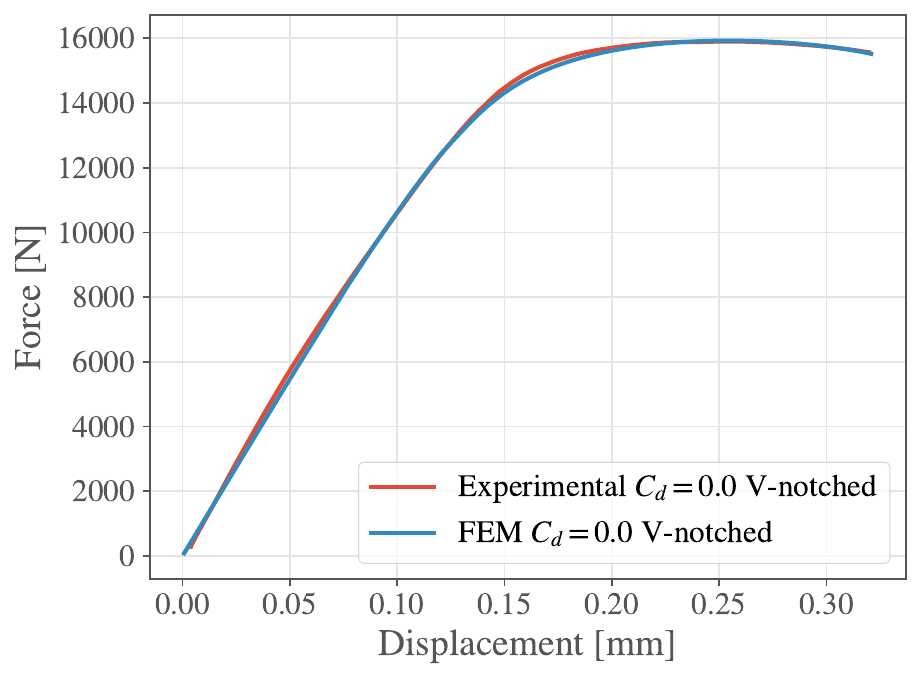}
        \\(a)
    \end{minipage}
    \hfill
    \begin{minipage}{0.45\textwidth}
        \centering
        \includegraphics[width=\linewidth]{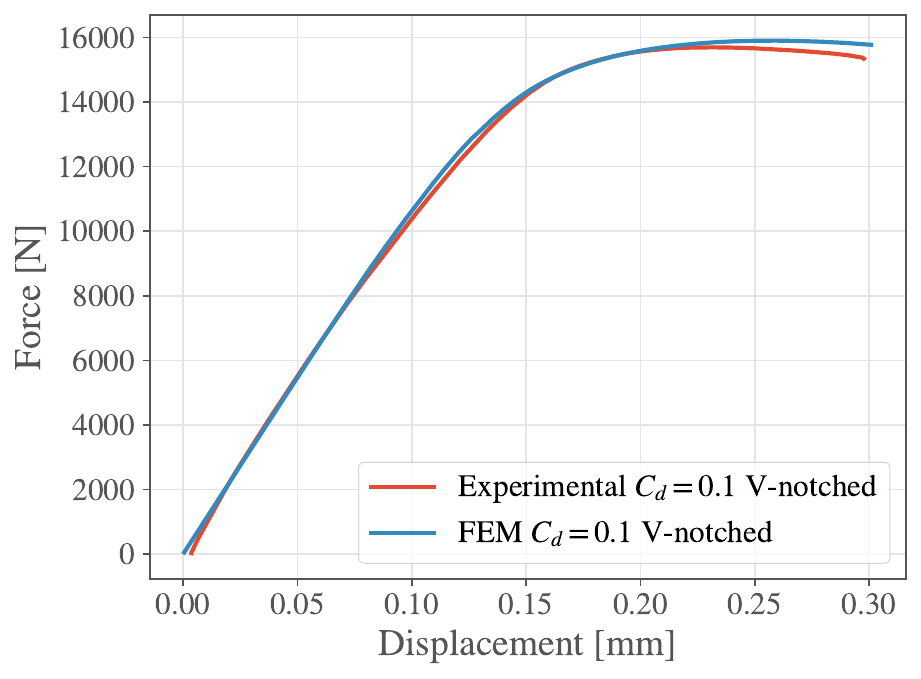}
        \\(b)
    \end{minipage}

    \vspace{0.3cm} 

    \begin{minipage}{0.45\textwidth}
        \centering
        \includegraphics[width=\linewidth]{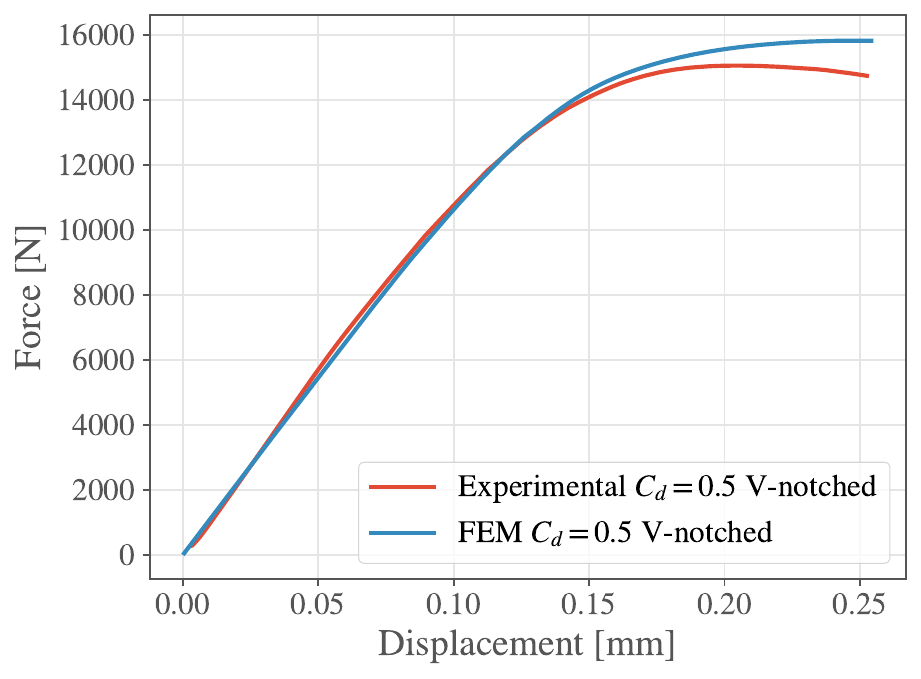}
        \\(c)
    \end{minipage}
    \hfill
    
    \caption{Comparison between experimental curves and FEM simulated curves for C$_\textup{d}=0.0$ (a),  C$_\textup{d}=0.1$ (b) and  C$_\textup{d}=0.5$ (c).}
    \label{fig:exp_vs_fem_vnotch}
\end{figure}

The H concentration of the three tests are reported in Table \ref{tab:Cdinvestigated}.
The GTN parameters for tests at $C_\textup{d}$ equals to  0.0 and 0.5 are those reported in Table~\ref{tab:GTN_all_param}, whereas the parameters for $C_\textup{d} = 0.1$ were obtained by linear interpolation from the trend shown in Fig.~\ref{fig:fn_en_trend}. 
The comparison between the experimental results and the FE simulations performed using the identified GTN parameters is reported in Fig. \ref{fig:exp_vs_fem_vnotch}. It can be observed that, while for $C_\mathrm{d}=0.0$ the FE model accurately reproduces the experimental response, for $C_\mathrm{d}=0.1$ and $C_\mathrm{d}=0.5$ the simulated curves systematically overestimate the measured force. This discrepancy can be attributed to the fact that the measured $C_\mathrm{d}$ represents an average value over the cross-section and is therefore not representative of the local hydrogen concentration in the highly triaxial stress state at the notch. 

A possible improvement to the FE solution could be the introduction of the ANSYS \texttt{EKILL} command, in the event that unrealistic deformation conditions are reached in the FE solution at the point of experimental failure. Since the error associated with $C_\mathrm{d}=0.1$ is relatively small, the element deactivation procedure is investigated only for the case $C_\mathrm{d}=0.5$. 

\begin{figure}[!ht]
    \centering
    \begin{minipage}{0.25\textwidth}
        \centering
        \includegraphics[width=\linewidth]{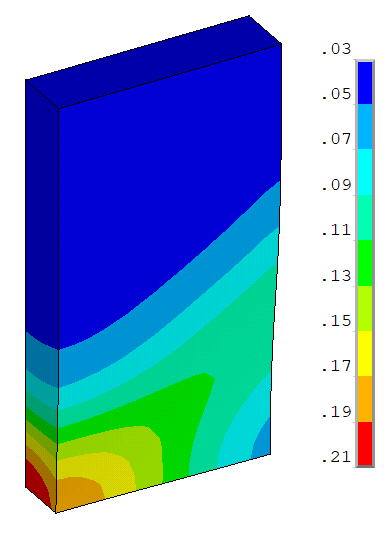}
        \\(a)
    \end{minipage}
    \hspace{2cm}  
    \begin{minipage}{0.37\textwidth}
        \centering
        \includegraphics[width=\linewidth]{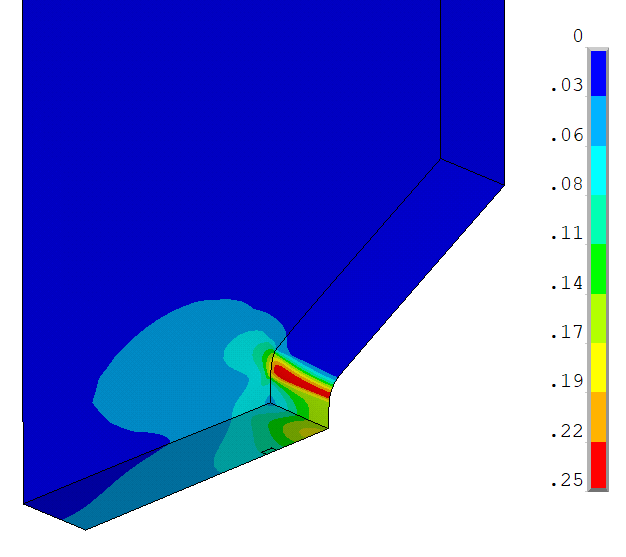}
        \\(b)
    \end{minipage}

    \vspace{0.3cm} 

    \hfill
    
    \caption{Contour plots of Von Mises total strain for the un-notched specimen (a) and V-notched specimen (b) at their respective experimental fracture displacement (C$_\textup{d}=0.5)$.}
    \label{fig:APDL_UTT_Vnotch}
\end{figure}

The adopted criterion is the total von Mises strain at the instant of experimental fracture for the un-notched specimen (Fig. \ref{fig:APDL_UTT_Vnotch} (a)), since the numerical response reproduces the experimental curve with high accuracy. 
In this case, a total von Mises strain of 21\% is observed at fracture. 
Conversely, for the V-notched specimen (Fig. \ref{fig:APDL_UTT_Vnotch} (b)), the total von Mises strain at experimental fracture reaches 25\% (without considering the killing option), which is higher than the value obtained for the un-notched specimen. 
For this reason, the element-killing option in ANSYS is introduced, adopting a total von Mises strain of 21\% as the criterion for the onset of element deactivation.

As shown in Fig.~\ref{fig:APDL_UTT_Vnotch} (b), approximately half of the ligament section of the V-notched specimen exhibits total equivalent deformation values greater than the fracture strain measured in the tensile test (7.0\%, Tab. \ref{tab:result_tensile_tests}), while the remaining portion shows values close to this threshold.

\begin{figure}[!ht]
    \centering
    \includegraphics[width=0.6\linewidth]{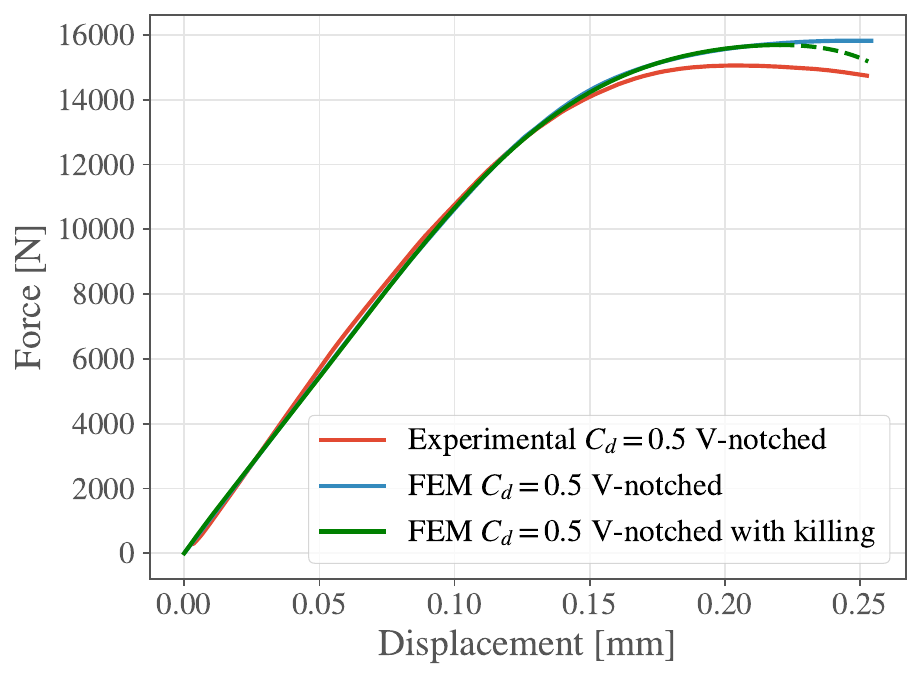}
    \caption{Comparison between experimental curve, FE curve without and with element killing option.}
    \label{fig:exp_vs_fem_kill_cd05}
\end{figure}
\begin{figure}
    \centering
    \includegraphics[width=0.45\linewidth]{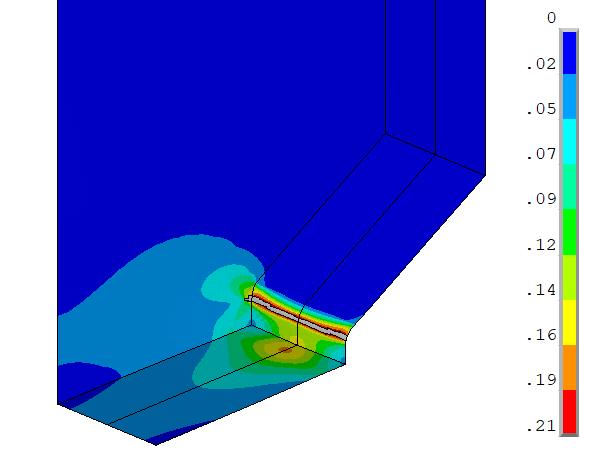}
    \caption{Contour plot of the Von Mises equivalent total strain of  the ANSYS simulation, with the \texttt{EKILL} option, at the experimental fracture displacement. The solution is reflected with respect to the $\textup{XY}$ plane, thus showing one-fourth of the specimen.}
    \label{fig:kill_cd05}
\end{figure}

The force--displacement curve obtained up to the maximum load, at which no elements have yet been deactivated, is shown as a continuous line in Fig.~\ref{fig:exp_vs_fem_kill_cd05}, while the continuation of the same curve (dotted line) represents the descending part induced by the element-killing. The solution obtained still overestimates the experimental curve in terms of maximum force, but represents a significant improvement on the FE curve without the killing option. The result of the FE simulation including the killing option is shown in Fig.~\ref{fig:kill_cd05}, where the solution is reflected with respect to the $\textup{XY}$ plane for graphical purposes.

From the FE simulation including the killing option, it can be observed, consistently with the results obtained without this option, that a second potential fracture zone is located in the ligament region, close to the surface. The center of the specimen, as expected due to the presence of the sharp notch, appears to be a less critical area. 
The proposed approach should be regarded as a pragmatic strategy to improve the FE response for complex geometries when the HE effect is described solely through the variation of the global GTN parameters. It is not intended to represent a rigorous fracture model. It is also important to emphasize that the primary objective of this work is the identification of the GTN parameters at different H concentrations from tensile tests on smooth specimens, rather than a comprehensive investigation of fracture in notched geometries in the presence of H, which would require a significantly broader experimental and numerical campaign.

In conclusion, it can be said that assuming constant GTN parameters does not allow to reproduce the material tensile response at high $C_\textup{d}$.

\section{Conclusions}
\label{Concl}
The results of this article can be summarized as follows:  
\begin{itemize}
    \item Five tensile tests were conducted on a MS-AHSS 1500 steel, including an as-received specimen and four pre-charged with hydrogen. 
    \item The proposed methodology, based on Bayesian Optimization, requires only five experimental tests to be carried out on a specimen with simple geometry.
    \item The GTN model without void coalescence was coupled with the multilinear isotropic hardening model (ANSYS) in order to represent effectively the tensile curve for the material at different hydrogen concentrations.
    \item A Bayesian multitask optimization approach, with a GP as a FE surrogate, was employed to identify the two unknown parameters of the GTN model related to voids nucleation for each average hydrogen content value.
    \item Significant computational benefits were achieved, compared to a simple trial-and-error method, with only 5 initial FE simulations for the GP training and with 10 maximum iterations for each $C_\textup{d}$.  
    \item The optimal curves within the defined parameter domain accurately reproduced the experimental tests, excluding the void coalescence section to avoid unnecessary complexity of the model and to keep computational time low, as this part of the curve is negligible compared to the nucleation part.  
    \item The trends observed for $\varepsilon_\textup{N}$ and $f_\textup{N}$ with increasing $C_\textup{d}$ provide a physically meaningful interpretation of HE, highlighting the role of void nucleation in driving premature failure. This insight makes the proposed methodology a valuable tool for designers aiming to simulate the behavior of hydrogen-affected materials at different concentration levels.  
    \item Finally, the best GTN parameters identified through the proposed procedure were implemented in ANSYS to reproduce the force--displacement response of the V-notched specimen. The agreement with the experimental results is satisfactory; however, for high values of $C_\mathrm{d}$ it becomes necessary to introduce a local variation of the GTN parameters as a function of the H concentration, or an alternative criteria aimed at reducing the stiffness of the elements in highly embrittled regions.

\end{itemize}


\section*{Declaration of Competing Interest}
The authors declare that they have no known competing financial
interests or personal relationships that could have appeared to influence
the work reported in this paper.

\section*{Data availability}
Experimental data can be found in: \href{https://github.com/AlessandroGuazzini/Gurson_Bayes-Python-APDL-codes/tree/09068589c701b1147a19c7af09f1222ca68af5d8/Experimental%20Data}{Experimental Data}.

\section*{Supplementary Material}
\label{Suppl_mat}
Supplementary material can be found in: \href{https://github.com/AlessandroGuazzini/Gurson_Bayes-Python-APDL-codes/blob/e6af77c0d8cd3da1dc716ff9ff93a4efd38e65b5/Supplementary%20Material/Bayes_Opt_Gurson_Hydrogen_supp_mat.pdf}{Supplementary Material Gurson-Bayes}. 

\section*{Code availability}
\label{code_avail}
 All simulations and computations were performed on a workstation equipped with an Intel (R) Core (TM) i7-14700HX CPU (2.10 GHz, 20 cores), 32 GB of RAM, and an NVIDIA GPU with 8 GB of memory, running Windows 11 Pro. In order to ensure full reproducibility of the proposed methodology, all simulations were performed in Python 3.10 with the following library versions: NumPy 1.26.4, SciPy 1.14.1, scikit-learn 1.5.2, pandas 2.2.3, matplotlib 3.9.2, GPyTorch 1.14, Pillow 10.4.0, and PyAnsys 2024.2.5. The version of ANSYS \texttt{APDL} was 2024.R2.
 
The scripts used can be found at the following  address: \href{https://github.com/AlessandroGuazzini/Gurson_Bayes-Python-APDL-codes.git}{Code Gurson-Bayes}.

\bibliographystyle{unsrtnat}
\bibliography{Bib_Gurson}

\appendix

\section{Meshing of ANSYS model}
\label{Mesh_model}
\begin{figure}[h!]
    \centering
    \begin{subfigure}[b]{0.25\textwidth}
        \includegraphics[width=\textwidth]{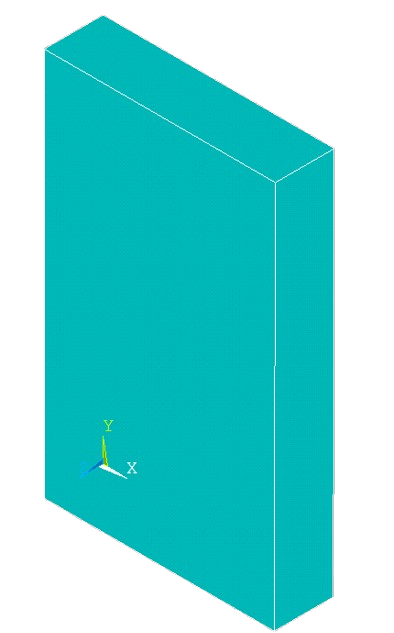}
        \caption{1 element}
    \end{subfigure}
    \hspace{0.02\textwidth}
    \begin{subfigure}[b]{0.25\textwidth}
        \includegraphics[width=\textwidth]{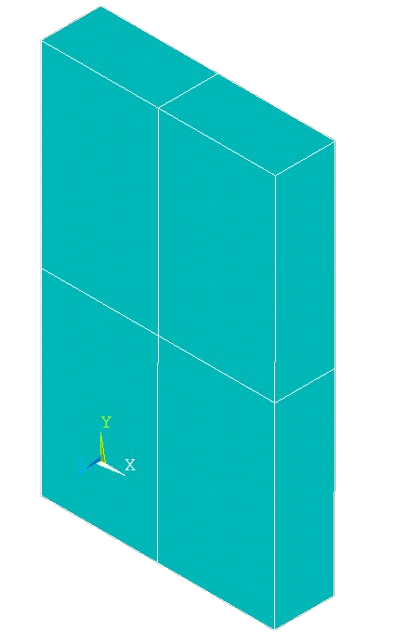}
        \caption{4 elements}
    \end{subfigure}
    \hspace{0.02\textwidth}
    \begin{subfigure}[b]{0.24\textwidth}
        \includegraphics[width=\textwidth]{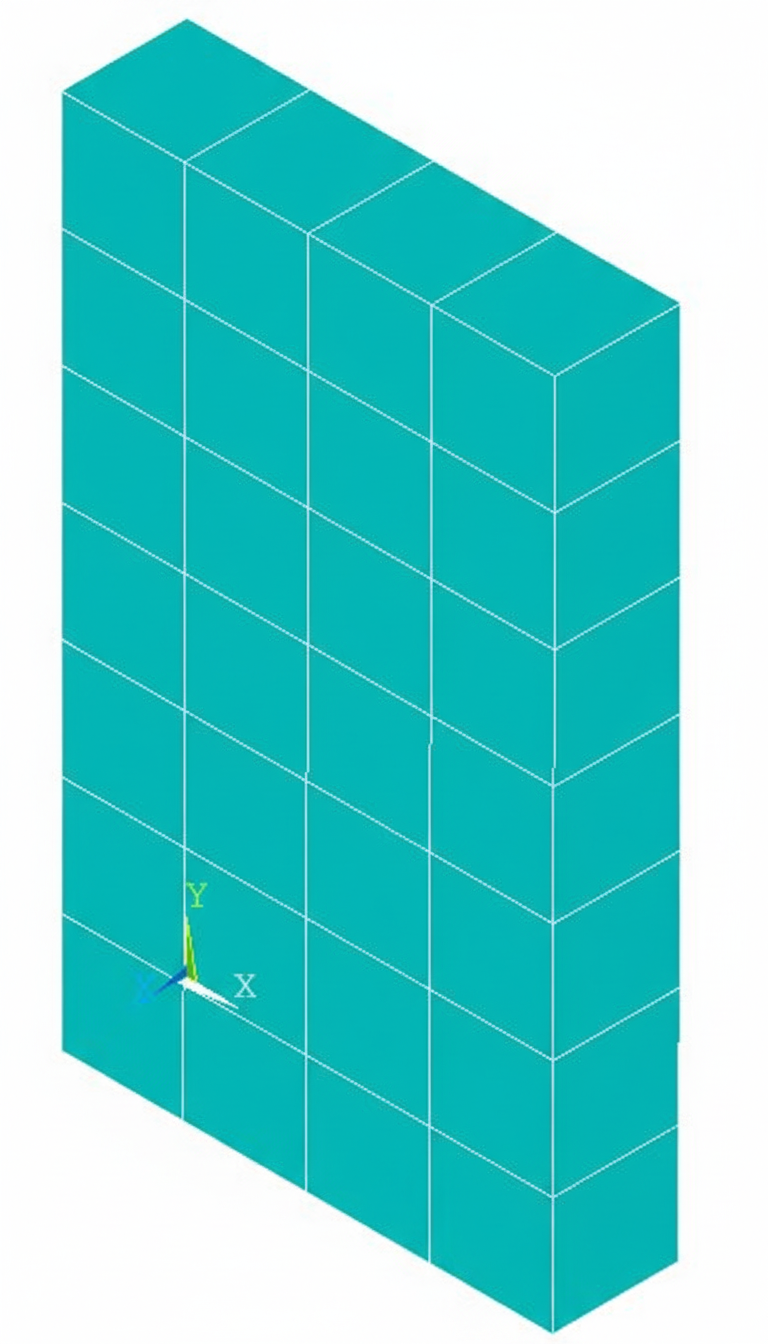}
        \caption{28 elements}
    \end{subfigure}

    \vspace{0.5em}

    \begin{subfigure}[b]{0.27\textwidth}
        \includegraphics[width=\textwidth]{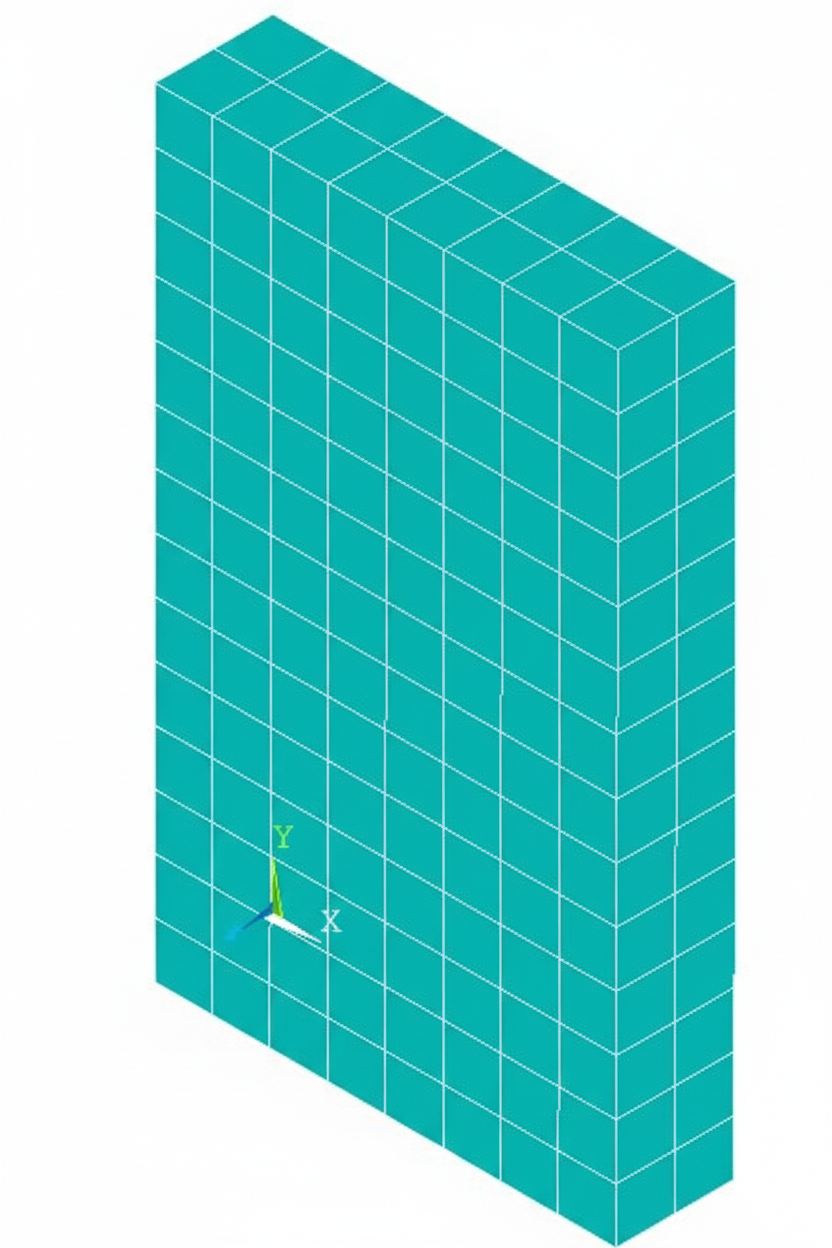}
        \caption{224 elements}
    \end{subfigure}
    \hspace{0.05\textwidth}
    \begin{subfigure}[b]{0.27\textwidth}
        \includegraphics[width=\textwidth]{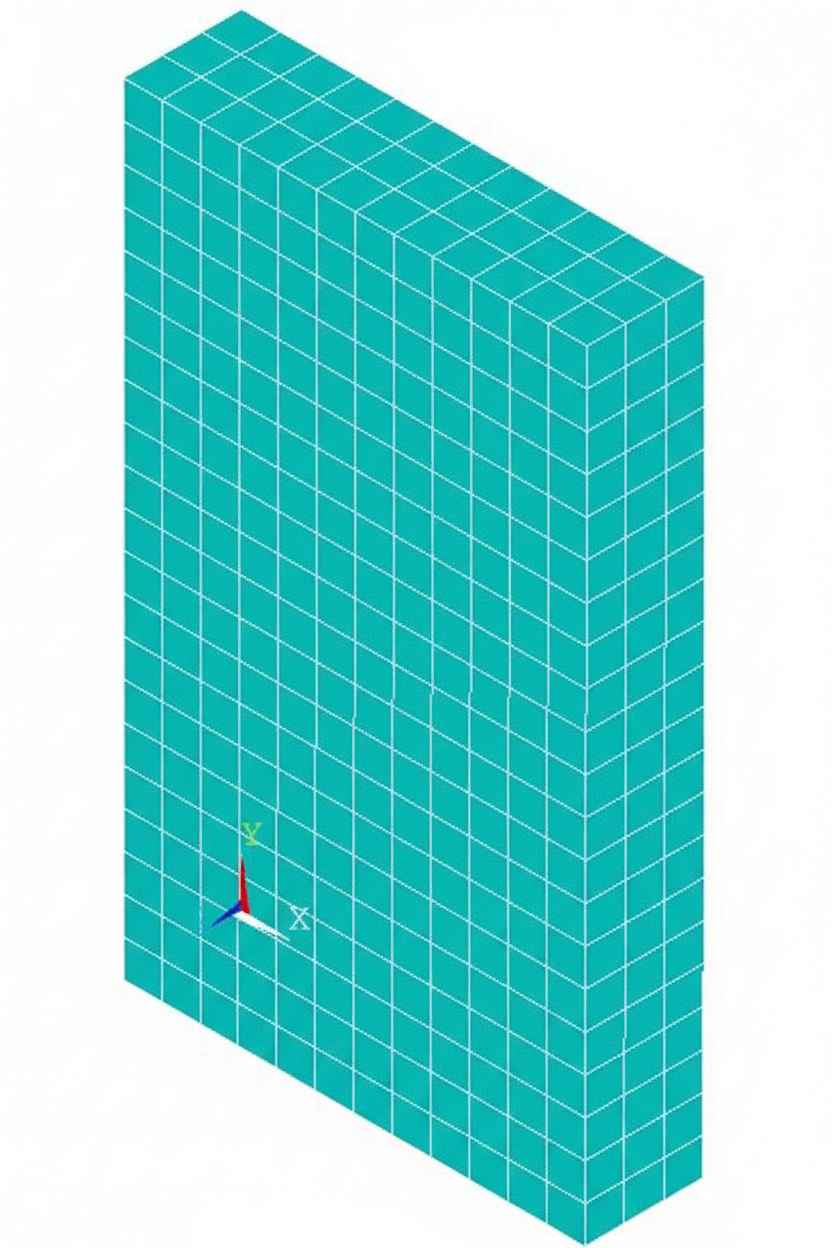}
        \caption{756 elements}
    \end{subfigure}

    \caption{Comparison of different mesh refinements.}
    \label{fig:mesh_comparison}
\end{figure}

Fig.~\ref{fig:mesh_comparison} shows the different levels of discretization used for the simulations depicted in Fig.~\ref{meshconvergence} (a). The mesh chosen for the construction of the database and for the method presented is the one with 224 elements, in which each element has an approximate size of 0.370~mm.

\section{PI \& EI acquisition functions}
\label{PI_EI_app}
A widely employed criterion is the \textit{Probability of Improvement} (PI), defined as the probability that the function value at $x$ improves upon $g(x^*)$. Given the GP posterior mean $\mu(x)$ and variance $\sigma^2(x)$, the PI can be written as
\begin{equation}
    \textup{PI}(x) = \mathbb{P}(I(x)>0\big)
    = \Phi\!\left(\frac{\mu(x) - g(x^*)}{\sigma(x)}\right),
\end{equation}
where $\Phi(z)$ denotes the cumulative distribution function (CDF) of the standard normal distribution.
A more informative criterion is the \textit{Expected Improvement} (EI), which considers not only the probability of improvement but also the expected \emph{magnitude} of the improvement. Formally, it is the expected value of $I(x) $ and considering a GP posterior is
\begin{equation}
\label{EI}
    \textup{EI}(x) \equiv \mathbb{E}[I(x)] = \int_{-\infty}^{\infty} I(x)\,\phi(z)\,\textup{d}z,
\end{equation}
where $\phi(z)$ is the probability density function (PDF) of the standard normal distribution $\mathcal{N}(0,1)$. This formulation of $\textup{EI}(x)$ naturally balances exploration (via $\sigma(x)$) and exploitation (via $\mu(x)$). By introducing an hyper-parameter $\xi$, one can explicitly control the balance between exploitation and exploration: larger values of $\xi$ promote exploration by encouraging the selection of points with higher uncertainty, while smaller values favor exploitation of the current best regions. Considering a GP posterior, Eq. (\ref{EI}) becomes:
\begin{equation}
    \textup{EI}(x;\,\xi) = \big(\mu(x) - g(x^*) - \xi \big) \,
    \Phi\!\left(\frac{\mu(x) - g(x^*) - \xi}{\sigma(x)}\right)
    + \sigma(x) \, \phi\!\left(\frac{\mu(x) - g(x^*) - \xi}{\sigma(x)}\right).
\end{equation}

\end{document}